\documentclass[superscriptaddress,amsmath,amssymb,aps,prb,twocolumn]{revtex4-2}
\usepackage{placeins}
\usepackage{amsmath,amssymb}
\usepackage{quantikz}
\usepackage[utf8]{inputenc}
\usepackage[T1]{fontenc}
\usepackage{comment}
\usepackage{amsmath}
\usepackage{amsfonts}
\usepackage{amssymb}
\usepackage{bm}
\usepackage{braket}
\usepackage{graphicx}
\usepackage[dvipsnames]{xcolor}
\usepackage[normalem]{ulem}
\usepackage{comment} 
\usepackage{hyperref}
\usepackage{algpseudocode}
\usepackage{amsthm}
\newtheorem{theorem}{Theorem}
\usepackage[ruled,vlined,linesnumbered]{algorithm2e}

\usepackage{quantikz}
\usepackage{amsmath}
\usepackage{graphicx}
\begin{document}

\title{A Two-Subspace Quantum Krylov Method for Finite-Temperature Dynamical Correlations}

\author{Hadi Rammal}
\email{hadi.rammal@u-bordeaux.fr}
\affiliation{Universit\'e de Bordeaux, CNRS, LOMA, UMR 5798, F-33400 Talence, France}

\author{Matthieu Saubanere}
\email{matthieu.saubanere@cnrs.fr}
\affiliation{Universit\'e de Bordeaux, CNRS, LOMA, UMR 5798, F-33400 Talence, France}

\begin{abstract}
Evaluating finite-temperature dynamical correlation functions
on quantum computers remains challenging, particularly due
to the difficulty of preparing thermal states of interacting
many-body systems. Inspired by the classical finite-temperature
Lanczos method (FTLM), we introduce a quantum Krylov framework
based on the construction of two Krylov subspaces, the estimation
of cross-Krylov matrix elements, and stochastic trace estimation.
The proposed approach avoids explicit thermal-state preparation
and physical real-time evolution, enabling the reconstruction
of the full temperature and frequency dependence from a single
set of quantum measurements. We establish explicit convergence
bounds demonstrating that the sufficient quantum query depth
scales at most polynomially with the Hamiltonian norm, inverse
temperature, and inverse spectral broadening, and at most
logarithmically with the inverse systematic spectral accuracy.
Numerical benchmarks for the one-dimensional Hubbard model demonstrate the robustness of the Chebyshev-based formulation against finite-sampling errors, with spectral accuracy systematically improving with increasing Krylov dimension even under a fixed measurement budget per matrix element.
\end{abstract}

\maketitle


The calculation of dynamical correlation functions is of
fundamental importance for understanding quantum many-body
systems. In condensed matter physics, these quantities
provide direct access to excitation spectra, collective
phenomena, transport properties, and the response of
interacting quantum systems to external perturbations
\cite{mahan2000many,coleman2015introduction}.
Their relevance extends across a broad range of
temperature regimes. Even in the infinite-temperature
limit, quantum systems exhibit nontrivial phenomena,
including anomalous transport
\cite{Chertkov1994,Gopalakrishnan2019}, impurity-induced
correlations \cite{KanaszNagy2017}, many-body localization
\cite{Abanin2019}, and excited-state quantum phase
transitions \cite{Caprio2008}. The high-temperature
regime is also relevant to experimental spectroscopic
techniques such as electron spin resonance (ESR)
\cite{Horowitz2012} and nuclear magnetic resonance
(NMR) \cite{Vandersypen2005}.

At intermediate and low temperatures, the interplay
between thermal fluctuations and electronic correlations
gives rise to complex dynamical behavior. In particular,
numerical studies based on the classical finite-temperature
Lanczos method (FTLM) have investigated optical
conductivity in the context of bad- and strange-metal
behavior \cite{Fratini2026Nature} and anomalous charge
transport \cite{Rammal2024,Rammal2026}.
The importance of vertex corrections in transport
calculations further highlights the need for unbiased
numerical approaches \cite{Vucicevic2019,Dasari2026}.
While classical methods such as the density matrix
renormalization group (DMRG) provide efficient and
systematically improvable ground-state calculations in
one dimension, finite-temperature dynamical correlations
remain considerably more challenging, even in
one-dimensional systems. These limitations motivate
the development of efficient and systematically
controllable quantum algorithms for investigating
thermal dynamical properties of strongly correlated
systems and interpreting experimental measurements.

Various quantum algorithms have been proposed to access
dynamical correlation functions, including approaches
based on real-time evolution \cite{Ref21,Ref32,Ref37},
quantum phase estimation \cite{Ref31,Ref34,Ref38,Ref39},
quantum signal processing and resolvent-based techniques
\cite{Ref22}, analog quantum simulation \cite{Ref33},
and quantum linear-response theory \cite{Ref35,Ref36}.
Of particular relevance to the present work are quantum
subspace-based approaches, which evaluate dynamical
response functions within reduced-dimensional subspaces.
Reinholdt et al.~\cite{Ref35} combined quantum
self-consistent linear-response theory with Davidson
subspace methods to calculate molecular response
properties. Similarly, quantum Lanczos and Krylov
subspace methods have been developed to evaluate
Green's functions and dynamical correlations through
continued-fraction representations and reduced-subspace
dynamics \cite{Baker2021,Jamet2022,Cortes2022,Irmejs2025}.
More recently, Nelson and Baczewski~\cite{Nelson2026}
extended a robust quantum Arnoldi formulation to
finite-temperature Green's functions using
thermofield-double states.

Despite these developments, comparatively few quantum
algorithms have explicitly addressed dynamical correlation
functions at finite temperatures. Several approaches have
primarily focused on the infinite-temperature regime,
including direct simulations of spin correlations using
quantum typicality \cite{Richter2021}, quantum generative
models based on phase estimation \cite{Ref39}, and quantum
protocols for NMR spectroscopy \cite{Khedri2024NMR}.
Direct quantum simulations of current-current correlation
functions for specific initial states have also been
explored \cite{Lee2026}.

At finite temperatures, quantum imaginary-time evolution
(QITE) has been extended to dynamical correlations through
thermal-state sampling and real-time evolution
\cite{Sun2021}. However, thermal-state preparation can
require substantial quantum resources for generic
interacting many-body systems
\cite{Ref39,Sagastizabal2021}.
For instance, preparing thermal pure quantum states
through nonunitary imaginary-time evolution can involve
a postselection success probability proportional to
$e^{\beta E_{\min}}Z(\beta)/D$
\cite{Coopmans2023}, which can become exponentially
small with increasing system size.
Although quantum typicality reduces stochastic sampling
requirements \cite{Mizukami2023,Riera2012,Richter2021,Powers2023,
Coopmans2023,Lunt2022}, it does not by itself eliminate
the cost of thermal-state preparation.
Energy-filtering approaches \cite{Seki2022,Lu2021,Cruz2025}
can circumvent explicit Gibbs-state preparation, but
their efficiency can depend on the overlap of the initial
states with the targeted energy windows.
Clock-register-based methods enable the simultaneous
estimation of dynamical correlations at multiple time
points with logarithmic measurement complexity in the
number of time points \cite{Brekly_correaltion},
assuming access to the underlying stationary state.

Finite-temperature quantum Krylov methods offer an
alternative route to thermal properties and have been
developed primarily for static thermodynamic observables
\cite{f3q5-cm1n,
Yamamoto2026RealTime,Kirby2026Szego}.
Their extension to dynamical correlations requires
reconstructing not only thermal contributions but also
transition matrix elements between different energy states.

In the present work, we introduce a finite-temperature
quantum Krylov (FTQK) framework inspired by the classical
finite-temperature Lanczos method (FTLM). We consider
two formulations: finite-temperature Chebyshev quantum
Krylov diagonalization (FTCQKD) and finite-temperature
orthogonal quantum Krylov diagonalization (FTOQKD).
The central idea is to separate the quantum estimation
of projected matrix elements within and between two
Krylov subspaces from the classical reconstruction of
thermal and dynamical properties. This approach avoids
explicit thermal-state preparation and physical
real-time evolution, enabling the reconstruction of
the full temperature, time, and frequency dependence
from a single set of quantum measurements. We establish explicit convergence bounds for
Gaussian-broadened finite-temperature dynamical
correlation functions, demonstrating that the sufficient
quantum query depth scales at most polynomially with
the Hamiltonian spectral half-width, inverse temperature,
and inverse spectral broadening, and at most
logarithmically with the inverse systematic spectral
accuracy. Furthermore, numerical benchmarks demonstrate
the robustness of the Chebyshev-based formulation against
finite-sampling errors, with spectral accuracy
systematically improving with increasing Krylov dimension
even under a fixed measurement budget per estimated
quantity. These findings highlight the potential of
FTQK, particularly its Chebyshev-based formulation,
for investigating thermal dynamical properties on
early fault-tolerant quantum computers.

The remainder of this paper is organized as follows.
In Sec.~\ref{sec:FTLM}, we review classical FTLM and
establish its theoretical convergence properties.
In Sec.~\ref{sec:FTQK}, we introduce the quantum
formulations and analyze their resource requirements.
In Sec.~\ref{sec:numerical_benchmarks}, we benchmark
FTQK for the finite-temperature optical conductivity
of the one-dimensional Hubbard model.
Finally, in Sec.~\ref{sec:robustness_scalability},
we investigate the robustness of FTCQKD against
finite-sampling errors and compare its spectral
reconstruction accuracy with that of the quantum
two-dimensional kernel polynomial method.

\label{sec:Motivation}
\section{Classical finite-temperature Lanczos method}

\label{sec:FTLM}

\subsection{Classical finite-temperature Lanczos method}

Here, we briefly recall the classical finite-temperature
Lanczos method (FTLM), emphasizing its central idea of
approximating the thermal and dynamical contributions to
correlation functions through Krylov subspace projections,
without requiring full diagonalization of the Hamiltonian.
We refer the reader to Refs.~\cite{Jaklic1994,Prelovsek2013}
for a detailed presentation of FTLM.
Closely related techniques for estimating traces of
matrix functions and reconstructing spectral densities
without full matrix diagonalization include stochastic
Lanczos quadrature \cite{Ubaru2017,Chen2024} and the
kernel polynomial method (KPM)
\cite{Weisse2004,Weisse2006,Chen2024}. Recent developments also include finite-temperature
Krylov methods based on imaginary-time evolution
\cite{Yamamoto2026FTiTK}.

We consider the finite-temperature dynamical correlation
function
\begin{equation}
C_{AB}(t)
=
\frac{1}{Z}
\operatorname{Tr}
\left[
e^{(-\beta+it)H}A e^{-itH}B
\right],
\label{eq:correlation_exact}
\end{equation}
where $Z=\operatorname{Tr}(e^{-\beta H})$ is the
partition function.

To avoid the explicit summation over the $\mathcal D$
basis states of the Hilbert space, the trace is
approximated by stochastic sampling over $R$ normalized
random vectors $|r\rangle$, drawn from an ensemble
satisfying
$\mathbb{E}[|r\rangle\langle r|]=I/\mathcal D$,
according to
\begin{equation}
\operatorname{Tr}(O)
\simeq
\frac{\mathcal D}{R}
\sum_{r=1}^{R}
\langle r|O|r\rangle.
\label{eq:stochastic_trace}
\end{equation}

Expanding the exponential operators in Taylor series
and employing stochastic trace estimation, the
correlation function can be approximated as
\begin{equation}
\begin{aligned}
C_{AB}(t)
\simeq
\frac{\mathcal D}{ZR}
\sum_{r=1}^{R}
\sum_{k,l=0}^{\infty}
&
\frac{(-\beta+it)^k(-it)^l}{k!\,l!}
\\
&\times
\langle r|H^k A H^l B|r\rangle.
\end{aligned}
\label{eq:correlation_stochastic_taylor}
\end{equation}The central idea of FTLM is to evaluate the moments
entering this expansion using two Krylov subspaces,
generated from $|r\rangle$ and $B|r\rangle$,
respectively:
\begin{equation}
\begin{aligned}
\mathcal K_M^{(r)}
&=
\operatorname{span}
\left\{H^k|r\rangle\right\}_{k=0}^{M-1},
\\
\widetilde{\mathcal K}_M^{(r)}
&=
\operatorname{span}
\left\{H^l B|r\rangle\right\}_{l=0}^{M-1}.
\end{aligned}
\label{eq:classical_krylov_subspaces}
\end{equation}Diagonalizing the Hamiltonian projected onto these
subspaces yields the Ritz energies and corresponding
Ritz states
$\{\epsilon_i^{(r)},|\psi_i^{(r)}\rangle\}$
and
$\{\widetilde\epsilon_j^{(r)},
|\widetilde\psi_j^{(r)}\rangle\}$.

The moments can then be expressed as
\begin{equation}
\langle r|H^k A H^l B|r\rangle
=
\sum_{i,j}
(\epsilon_i^{(r)})^k
(\widetilde\epsilon_j^{(r)})^l
W_{ij}^{(r)},
\label{eq:krylov_moments}
\end{equation}
where the transition weights are defined as
\begin{equation}
\begin{aligned}
W_{ij}^{(r)}
={}&
\langle r|\psi_i^{(r)}\rangle
\langle\psi_i^{(r)}|A|
\widetilde\psi_j^{(r)}\rangle
\\
&\times
\langle\widetilde\psi_j^{(r)}|B|r\rangle.
\end{aligned}
\label{eq:transition_weights}
\end{equation}Equation~\eqref{eq:krylov_moments} is exact for
$k,l<M$ in exact arithmetic, since the corresponding
Krylov subspaces contain all the vectors required
to evaluate these moments.
For the partition function, the Gaussian quadrature
property of the Lanczos projection guarantees exact
moment matching up to degree $2M-1$
\cite{Ubaru2017,Chen2024}, leading to a stronger
convergence guarantee.

The central approximation underlying FTLM, and hence
our quantum extension, is to use the reduced Krylov
representation to approximate higher-order moments
($k\geq M$ or $l\geq M$), beyond the regime of
guaranteed exact moment matching.
The accuracy of this approximation is governed by
the Krylov subspace dimension, the inverse temperature,
the evolution time, and the spectral properties of
the Hamiltonian. Resumming the exponential series then yields the
FTLM approximation to the correlation function,
\begin{equation}
\begin{aligned}
C_{AB}^{\mathrm{FTLM}}(t)
=
\frac{1}{\mathcal Z_R}
\sum_{r=1}^{R}\sum_{i,j}
&
e^{-\beta\epsilon_i^{(r)}}
e^{-it(\widetilde\epsilon_j^{(r)}
-\epsilon_i^{(r)})}
W_{ij}^{(r)},
\end{aligned}
\label{eq:correlation_ftlm_time}
\end{equation}
where
\begin{equation}
\mathcal Z_R
=
\sum_{r=1}^{R}\sum_i
e^{-\beta\epsilon_i^{(r)}}
|\langle r|\psi_i^{(r)}\rangle|^2
\label{eq:ftlm_partition_function}
\end{equation}
is the FTLM partition-function estimator, with the
common stochastic prefactor $\mathcal D/R$ omitted. Equations~\eqref{eq:correlation_ftlm_time}
and~\eqref{eq:ftlm_partition_function} show that the
evaluation of finite-temperature dynamical correlations
reduces to the determination of temperature- and
time-independent quantities within the two Krylov
subspaces. This separation provides the basis for
the quantum formulation developed below.

\subsection{Convergence with the Krylov subspace dimension}
\label{sec:krylov_convergence}

FTLM has been widely
employed to investigate the dynamical properties of
strongly correlated quantum systems, with applications
ranging from charge transport and optical conductivity
\cite{Jaklic1994Conductivity,Jaklic1995Charge,Ulaga2020Charge}
to spin dynamics and magnetic response
\cite{Jaklic1995Spin,Jaklic1995Universal,
Ulaga2021Spin,Prelovsek2021Kagome,Kokalj2009Dynamics},
thermal transport and thermoelectric phenomena
\cite{Ulaga2022Thermal,Ulaga2023Thermoelectric},
and transport in systems with electron--boson interactions
\cite{Rammal2024,Rammal2026}.

Although the convergence properties of Krylov approximations
to matrix functions have been extensively studied
\cite{Saad1992,Kressner2018,Li2022FTLM},
explicit convergence bounds for analytic matrix functions
have also been established in the context of stochastic
Lanczos quadrature~\cite{Ubaru2017,Chen2024}.
Here, we extend these approximation arguments to
finite-temperature dynamical correlation functions
involving two Krylov subspaces.
The following theorem establishes an explicit exponential
convergence bound for Gaussian-broadened dynamical
correlation functions within FTLM, uniform in frequency,
and relates the convergence rate to the Hamiltonian norm,
inverse temperature, and spectral broadening.
This result provides a theoretical convergence guarantee
for classical FTLM and serves as the basis for the
quantum resource analysis developed below.

\begin{theorem}[Convergence of Gaussian-broadened FTLM]
\label{thm:krylov_convergence}

Let $H$ be a finite-dimensional Hermitian Hamiltonian
with $h=\|H\|>0$, and let $A$ and $B$ be bounded
operators. Consider the Gaussian-broadened
finite-temperature correlation function at inverse
temperature $\beta\geq 0$ and spectral broadening
$\gamma>0$.

Let $C_{\gamma,M,R}(\omega)$ denote its FTLM
approximation constructed using the full Krylov
subspaces of order $M$ generated from $R$ normalized
random reference states, and let
$C_{\gamma,R}(\omega)$ denote the corresponding
exact stochastic estimator evaluated using the
same random states.

Assuming exact projected matrix elements and exact
arithmetic, for
$M\geq\max\{1,8\beta h\}$, the systematic Krylov
approximation error satisfies
\begin{equation}
\begin{aligned}
\mathcal E_K(M)
&=
\sup_{\omega\in\mathbb R}
\left|
C_{\gamma,M,R}(\omega)
-
C_{\gamma,R}(\omega)
\right|
\\
&\leq
\frac{C\|A\|\|B\|}{\gamma}
\left[
e^{-cM+3\beta h}
+
e^{-\frac{\gamma^2M^2}{128h^2}+2\beta h}
\right],
\end{aligned}
\label{eq:krylov_convergence}
\end{equation}
where $C>0$ is a universal numerical constant and
$c=\ln(4)-5/4>0$.

Consequently, a sufficient Krylov dimension to
achieve a prescribed systematic spectral accuracy
$\epsilon$ is
\begin{equation}
M=
\mathcal O\left(
\beta h+\mathcal L_\epsilon
+
\frac{h}{\gamma}
\sqrt{\beta h+\mathcal L_\epsilon}
\right),
\label{eq:krylov_dimension}
\end{equation}
where
\begin{equation}
\mathcal L_\epsilon
=
\max\left\{
1,
\ln\left(
\frac{2C\|A\|\|B\|}
{\gamma\epsilon}
\right)
\right\}.
\end{equation}

\end{theorem}

\noindent The proof is provided in
Appendix~\ref{app:krylov_convergence}.

Theorem~\ref{thm:krylov_convergence} isolates the
systematic Krylov approximation error from the
stochastic trace estimation error.
The latter exhibits a root-mean-square scaling of
$\mathcal{O}(R^{-1/2})$ at fixed frequency for
independent isotropic random reference states
\cite{Avron2011Trace,Steinigeweg2014Typicality}.
Consequently, when comparing FTLM with exact
diagonalization, the exponential convergence with
$M$ persists until the stochastic trace estimation
error becomes dominant.

The Gaussian-broadened spectral response considered
by Roggero~\cite{Roggero2020} corresponds, up to
normalization and an energy shift, to the
zero-temperature limit of our formulation with
$A=B^\dagger$.
Here, we establish convergence bounds for the more
general case of finite-temperature dynamical
correlations involving two Krylov subspaces. Importantly, these convergence bounds depend only on
the underlying Krylov subspaces and not on the basis
used to represent them. In the absence of matrix-element
estimation errors and additional subspace truncation,
they therefore apply equally to classical FTLM,
FTCQKD, and FTOQKD. Furthermore, since both the normalized correlation
function and the underlying Krylov subspaces are
invariant under a constant energy shift, the bounds
in Theorem~\ref{thm:krylov_convergence} also hold
with $h$ replaced by the spectral half-width
$(E_{\max}-E_{\min})/2$.

Equation~\eqref{eq:krylov_convergence} establishes
at least exponential convergence of the systematic
Krylov approximation error with increasing $M$.
Importantly, the bound explicitly captures the
dependence of the convergence on the Hamiltonian norm,
inverse temperature, spectral broadening, and
operator norms. At fixed Hamiltonian, temperature, observables,
and spectral broadening, Eq.~\eqref{eq:krylov_dimension}
establishes that a sufficient Krylov subspace dimension
to achieve a prescribed systematic spectral accuracy
$\epsilon$ scales as
\begin{equation}
    M=\mathcal{O}\left(\log\frac{1}{\epsilon}\right).
    \label{eq:krylov_dimension_scaling}
\end{equation}Beyond this logarithmic dependence on the target
accuracy, the bound explicitly characterizes the
dependence of the required Krylov dimension on the
physical parameters. In particular, the ratio
$h/\gamma$ reflects the increasing Krylov dimension
required to resolve finer spectral features, while
the dependence on $\beta h$ accounts for the
approximation of the thermal contributions.

At infinite temperature, the thermal contribution
to the approximation error vanishes, and the
sufficient Krylov dimension reduces to
\begin{equation}
    M=\mathcal{O}\left(
    \mathcal L_\epsilon+
    \frac{h}{\gamma}\sqrt{\mathcal L_\epsilon}
    \right).
\end{equation}
Consequently, for fixed spectral broadening and
target accuracy, and bounded observable norms,
the sufficient Krylov dimension scales at most
linearly with the Hamiltonian norm. These convergence guarantees constitute the
theoretical basis for the quantum query-depth
analysis presented below.

\section{Quantum Algorithm}
\label{sec:FTQK}
Building on the spectral representation of classical
FTLM, we formulate a quantum algorithm in which the
quantum computational task is restricted to the
estimation of matrix elements within the two Krylov
subspaces. The Ritz energies $\epsilon_i^{(r)}$ and
$\widetilde{\epsilon}_j^{(r)}$, together with the
transition weights $W_{ij}^{(r)}$, are subsequently
obtained through classical post-processing of the
measured matrix elements.

Since these quantities are independent of temperature
and physical evolution time, the full temperature,
time, and frequency dependence of the correlation
function can be reconstructed from a single set of
quantum measurements, without explicit thermal-state
preparation or physical real-time evolution.
\subsection{Preparation of the Initial Krylov States}

For each random state $|r\rangle$, the quantum FTLM
algorithm requires two initial states,
$|r\rangle$ and
$|\widetilde r\rangle=B|r\rangle/\|B|r\rangle\|$,
from which the two Krylov subspaces are generated. Although generic Haar-random states require exponential
preparation resources, unbiased stochastic trace estimation
only requires a random-state ensemble satisfying
$\mathbb{E}[|r\rangle\langle r|]=I/\mathcal D$.
An efficiently preparable alternative is provided by
the quantum Hutchinson-type random-phase states
introduced in Ref.~\cite{Shen2026DiagonalDesign}.
These states can be prepared with a circuit depth of
$\mathcal{O}(\log\mathcal D)$ and a total gate count
of $\mathcal{O}(\log^2\mathcal D)$, assuming
all-to-all qubit connectivity.
Related random-state preparation strategies have been
employed in quantum finite-temperature Lanczos
methods~\cite{f3q5-cm1n} and energy-filtering
approaches~\cite{Seki2022}.
Furthermore, the combination of pseudorandom states
and quantum estimation of Chebyshev moments has been
demonstrated on quantum hardware for density-of-states
reconstruction~\cite{Summer2024}.

The preparation of the second initial state
$|\widetilde r\rangle$ depends on the operator $B$.
For unitary operators, this state is obtained directly
by applying $B$ to $|r\rangle$. For a general
nonunitary operator, one may employ a block encoding
of $B/\alpha_B$, where $\alpha_B\geq\|B\|$,
followed by postselection of the ancillary qubits
in the all-zero state.
The success probability is given by
\begin{equation}
    p_B^{(r)}
    =
    \frac{\|B|r\rangle\|^2}{\alpha_B^2}.
    \label{eq:initial_state_success_probability}
\end{equation}
For an isotropic ensemble of random reference states,
the average success probability reads
\begin{equation}
    \mathbb{E}_r[p_B^{(r)}]
    =
    \frac{\operatorname{Tr}(B^\dagger B)}
    {\mathcal D\alpha_B^2}.
    \label{eq:average_success_probability}
\end{equation}
For extensive observables satisfying
$\alpha_B=\Theta(N)$ and
$\operatorname{Tr}(B^\dagger B)/\mathcal D=\Theta(N)$,
as is common for sums of local traceless observables,
the average success probability scales as
$\Theta(N^{-1})$.
For the current operator considered in this work,
this scaling is established analytically in
Appendix~\ref{app:initial_state_preparation},
where numerical results also illustrate the decreasing
fluctuations among random reference states with
increasing system size.
For typical reference states with comparable success
probabilities, the preparation overhead therefore
grows only linearly with the physical system size.

Upon successful postselection, the system is projected
onto $|\widetilde r\rangle$, while the normalization
factor entering the FTLM transition weights can be
obtained by estimating the success probability through
$\|B|r\rangle\|=\alpha_B\sqrt{p_B^{(r)}}$.

While the construction of the second projected
Hamiltonian can employ postselected preparations
of $|\widetilde r\rangle$, the evaluation of
cross-Krylov matrix elements does not require
coherent preparation of the two initial states,
as demonstrated in
Sec.~\ref{subsec:transition_weights}. Further details on the initial-state preparation
and the associated resource requirements are provided
in Appendix~\ref{app:initial_state_preparation}.

\subsection{Quantum Krylov Subspace Construction
and Ritz Energies}

Once the two initial states $|r\rangle$ and
$|\widetilde r\rangle$ have been prepared,
the corresponding Krylov subspaces can be constructed
using different quantum Krylov algorithms.
In this work, we consider two complementary approaches:
a nonorthogonal formulation based on Chebyshev
polynomials of the Hamiltonian \cite{kirby2023lanczos}
and the recently introduced orthogonal quantum Krylov
diagonalization (OQKD) method
\cite{rammal2026orthogonalquantumkrylovdiagonalisation}.
Both approaches provide reduced representations of
the Hamiltonian within the Krylov subspaces generated
from the two initial states.

Denoting the corresponding Krylov basis vectors by
$\{|q_n^{(r)}\rangle\}$ and
$\{|\widetilde q_n^{(r)}\rangle\}$,
the projected Hamiltonian matrices are defined as
\begin{equation}
H_{mn}^{(r)}
=
\langle q_m^{(r)}|H|q_n^{(r)}\rangle,
\qquad
\widetilde H_{mn}^{(r)}
=
\langle\widetilde q_m^{(r)}|H|
\widetilde q_n^{(r)}\rangle.
\end{equation}
For nonorthogonal Krylov bases, the corresponding
overlap matrices are additionally required,
\begin{equation}
S_{mn}^{(r)}
=
\langle q_m^{(r)}|q_n^{(r)}\rangle,
\qquad
\widetilde S_{mn}^{(r)}
=
\langle\widetilde q_m^{(r)}|
\widetilde q_n^{(r)}\rangle.
\end{equation}Both quantum Krylov diagonalization approaches require
the estimation of only $\mathcal{O}(M)$ distinct
quantities for each initial state. In the Chebyshev-based
formulation, the projected Hamiltonian and overlap
matrices are reconstructed from the same set of
Chebyshev moments \cite{kirby2023lanczos}.
In the OQKD formulation, the orthonormality of the
Krylov basis eliminates the need to estimate the
overlap matrix, while the tridiagonal structure of
the projected Hamiltonian requires only
$\mathcal{O}(M)$ Lanczos coefficients
\cite{rammal2026orthogonalquantumkrylovdiagonalisation}.

Once the required matrices have been obtained from
quantum measurements, the Ritz energies and
eigenvector coefficients are determined classically
by solving the generalized eigenvalue problems
\begin{equation}
H^{(r)} U^{(r)}
=
S^{(r)} U^{(r)} E^{(r)},
\end{equation}
and
\begin{equation}
\widetilde H^{(r)} \widetilde U^{(r)}
=
\widetilde S^{(r)}
\widetilde U^{(r)}
\widetilde E^{(r)}.
\end{equation}
Here, $E^{(r)}$ and $\widetilde E^{(r)}$ are
diagonal matrices containing the Ritz energies
$\epsilon_i^{(r)}$ and $\widetilde\epsilon_j^{(r)}$,
respectively, while $U^{(r)}$ and $\widetilde U^{(r)}$
contain the corresponding eigenvector coefficients,
normalized according to
\begin{equation}
(U^{(r)})^\dagger S^{(r)} U^{(r)}=I,
\end{equation}
and analogously for $\widetilde U^{(r)}$.

For orthonormal Krylov bases, the overlap matrices
reduce to the identity, and the generalized
eigenvalue problems become ordinary eigenvalue
problems. Although the two formulations are
mathematically equivalent when they span the same
Krylov subspaces, their numerical stability and
quantum resource requirements may differ substantially,
particularly in the presence of finite-sampling errors.
\subsection{Evaluation of Transition Weights}
\label{subsec:transition_weights}

The evaluation of the transition weights $W_{ij}^{(r)}$
requires, in addition to the projected Hamiltonian
and overlap matrices, the matrix elements of the
operator $A$ between the two Krylov subspaces,
\begin{equation}
(A_R^{(r)})_{mn}
=
\langle q_m^{(r)}|A|
\widetilde q_n^{(r)}\rangle.
\label{eq:cross_krylov_matrix}
\end{equation}

\begin{figure}[t]
    \centering
    \includegraphics[
        width=\columnwidth
    ]{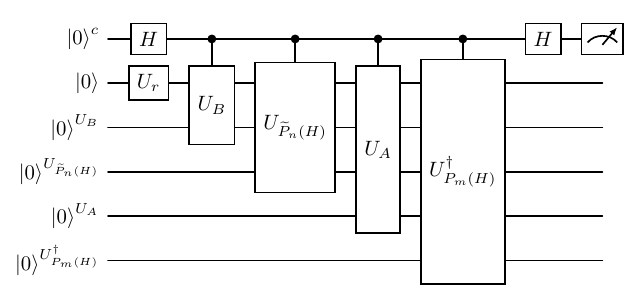}
    \caption{
    Generalized Hadamard-test circuit for the
    postselection-free estimation of unnormalized
    cross-Krylov matrix elements.
    The circuit incorporates the block encoding
    of $B$ directly, avoiding the explicit preparation
    of the normalized second initial Krylov state.
    The circuit shown estimates the real part of
    the corresponding matrix element.
    }
    \label{fig:cross_krylov_circuit}
\end{figure}

For polynomial-generated Krylov subspaces, the
basis vectors can generally be expressed as
\begin{equation}
\begin{aligned}
|q_m^{(r)}\rangle
&=
P_m^{(r)}(H)|r\rangle,
\\
|\widetilde q_n^{(r)}\rangle
&=
\widetilde P_n^{(r)}(H)|\widetilde r\rangle,
\end{aligned}
\end{equation}
where the polynomials may depend on the initial
state and the chosen Krylov formulation. Rather than explicitly preparing the normalized
second initial Krylov state
$|\widetilde r\rangle=B|r\rangle/\|B|r\rangle\|$,
we directly estimate the unnormalized cross-Krylov
matrix elements
\begin{equation}
\begin{aligned}
(\mathcal A_R^{(r)})_{mn}
&=
\|B|r\rangle\|(A_R^{(r)})_{mn}
\\
&=
\langle r|
P_m^{(r)}(H)^\dagger
A\widetilde P_n^{(r)}(H)B
|r\rangle.
\end{aligned}
\label{eq:cross_krylov_polynomial}
\end{equation}These quantities can be estimated using generalized
Hadamard tests incorporating the block encodings
of $B$, $\widetilde P_n^{(r)}(H)$, $A$, and
$P_m^{(r)}(H)^\dagger$, as illustrated in
Fig.~\ref{fig:cross_krylov_circuit}.

The circuit first prepares the random reference state
$|r\rangle$ and initializes the control qubit in
the state $|+\rangle$.
The controlled block encodings of $B$,
$\widetilde P_n^{(r)}(H)$, $A$, and
$P_m^{(r)}(H)^\dagger$ are then applied sequentially,
with independent block-encoding ancillary registers
initialized in the all-zero state.
Since the reference state is common to both branches
of the Hadamard test, its preparation does not
require controlled operations.

The unnormalized cross-Krylov matrix elements
are obtained as
\begin{equation}
(\mathcal A_R^{(r)})_{mn}
=
\alpha_B\alpha_n\alpha_A\alpha_m
\left(
\langle X_c\rangle+i\langle Y_c\rangle
\right),
\label{eq:cross_krylov_hadamard}
\end{equation}
where $\alpha_B$, $\alpha_n$, $\alpha_A$, and
$\alpha_m$ denote the block-encoding normalization
factors associated with $B$,
$\widetilde P_n^{(r)}(H)$, $A$, and
$P_m^{(r)}(H)$, respectively.
For the Chebyshev-based formulation, the polynomial
normalization factors satisfy
$\alpha_m=\alpha_n=1$, yielding
\begin{equation}
\frac{(\mathcal A_R^{(r)})_{mn}}
{\alpha_A\alpha_B}
=
\langle X_c\rangle+i\langle Y_c\rangle.
\end{equation}

Importantly, this measurement protocol requires
neither postselection nor amplitude amplification
for the estimation of the cross-Krylov matrix
elements.
The normalization associated with the block
encoding of $B$ is incorporated directly into
the measured expectation values.
A detailed derivation of the measurement protocol
is provided in
Appendix~\ref{app:cross_krylov_measurement}. Alternatively, when coherent preparation of the two
initial Krylov states is available, the normalized
cross-Krylov matrix elements can be estimated using
the protocol described in Appendix~\ref{app:cross_krylov_measurement}.
For FTCQKD, the corresponding block-encoding
normalization factor reduces to $\alpha_A$, while
the factor $\|B|r\rangle\|$ is incorporated separately
into the transition weights.

Once the unnormalized cross-Krylov matrix has been
evaluated, the corresponding transition matrix
elements between the Ritz states are reconstructed
classically as
\begin{equation}
\begin{aligned}
&\|B|r\rangle\|
\langle\psi_i^{(r)}|A|
\widetilde\psi_j^{(r)}\rangle
\\
&\qquad=
\left[
(U^{(r)})^\dagger
\mathcal A_R^{(r)}
\widetilde U^{(r)}
\right]_{ij}.
\end{aligned}
\label{eq:ritz_transition_elements}
\end{equation}Since the first vectors of the two Krylov bases
correspond to their normalized initial states,
the remaining overlap factors are given by
\begin{equation}
\begin{aligned}
\langle r|\psi_i^{(r)}\rangle
&=
[S^{(r)}U^{(r)}]_{0i},
\\
\langle\widetilde\psi_j^{(r)}|B|r\rangle
&=
\|B|r\rangle\|
[\widetilde S^{(r)}
\widetilde U^{(r)}]_{0j}^{*}.
\end{aligned}
\label{eq:ritz_initial_overlaps}
\end{equation}

The transition weights are therefore reconstructed
entirely through classical post-processing as
\begin{equation}
\begin{aligned}
W_{ij}^{(r)}
={}&
[S^{(r)}U^{(r)}]_{0i}
\\
&\times
\left[
(U^{(r)})^\dagger
\mathcal A_R^{(r)}
\widetilde U^{(r)}
\right]_{ij}
\\
&\times
[\widetilde S^{(r)}
\widetilde U^{(r)}]_{0j}^{*}.
\end{aligned}
\label{eq:quantum_ftlm_weights}
\end{equation}
In this expression, the normalization factor
$\|B|r\rangle\|$ is already incorporated into
the measured cross-Krylov matrix and therefore
does not need to be estimated separately for
the reconstruction of the transition weights.

Equation~\eqref{eq:quantum_ftlm_weights}
provides a unified formulation for both
orthonormal and nonorthogonal Krylov bases.
In the orthonormal case,
$S^{(r)}=\widetilde S^{(r)}=I$,
and the overlap factors reduce to the first
components of the corresponding Ritz eigenvectors. Unlike the projected Hamiltonian and overlap
matrices, whose reconstruction requires only
$\mathcal{O}(M)$ distinct quantities in both
Krylov formulations, the evaluation of the
cross-Krylov matrix generally requires
$\mathcal{O}(M^2)$ distinct matrix elements.
This additional measurement requirement
constitutes a fundamental difference between
quantum Krylov energy estimation and the
evaluation of dynamical correlation functions.
\subsection{Quantum Resource Scaling}
\label{sec:quantum_resource_scaling}

According to Theorem~\ref{thm:krylov_convergence},
a sufficient Krylov subspace dimension to achieve
a prescribed systematic spectral accuracy $\epsilon$
scales as
\begin{equation}
M=
\mathcal{O}\left(
\beta h+\mathcal L_\epsilon
+
\frac{h}{\gamma}
\sqrt{\beta h+\mathcal L_\epsilon}
\right),
\end{equation}
where $\mathcal L_\epsilon$ is defined in
Theorem~\ref{thm:krylov_convergence}.
Since the sequential quantum query depth scales
linearly with $M$, the same scaling applies to the
sufficient quantum query depth.
In particular, at fixed Hamiltonian, temperature,
and spectral broadening, the sufficient query depth
scales as $\mathcal{O}(\log(1/\epsilon))$, assuming
exact matrix-element estimation and no truncation
of the Krylov subspaces.

The measurement complexity, however, depends on both
the number of distinct quantities to be estimated,
which scales as $\mathcal{O}(RM^2)$ for the evaluation
of dynamical correlation functions, and the number
of measurements required to estimate each quantity.
The latter depends on the underlying quantum Krylov
subroutine and on the sensitivity of the spectral
reconstruction to statistical errors.
In both CQKD and OQKD, the measurement requirements
may increase exponentially with $M$, owing to the
ill-conditioning of the overlap matrices in
CQKD~\cite{Epperly2022,kirby2023lanczos,
Kirby2024Errors,Lee2024} and the growing
normalization factors of the Lanczos polynomials in
OQKD~\cite{rammal2026orthogonalquantumkrylovdiagonalisation}.
Such exponential growth does not necessarily preclude
polynomial measurement complexity in the inverse
target accuracy, as illustrated in the context of
ground-state energy estimation
\cite{kirby2023lanczos,Zhang2024MeasurementEfficient,
Perrin2026OQSD}.
For the measurement protocol of
Eq.~\eqref{eq:cross_krylov_hadamard},
estimating an unnormalized cross-Krylov matrix
element to an absolute statistical precision
$\eta$ requires a sufficient number of measurements
scaling as
\begin{equation}
N_{\mathrm{shots}}^{(m,n)}
=
\mathcal{O}\left(
\frac{
\alpha_B^2\alpha_A^2\alpha_m^2\alpha_n^2
}{\eta^2}
\right).
\end{equation}
For FTCQKD, the Chebyshev polynomial normalization
factors satisfy $\alpha_m=\alpha_n=1$, yielding
a total cross-Krylov measurement cost of
\begin{equation}
N_{\mathrm{cross}}
=
\mathcal{O}\left(
\frac{RM^2\alpha_A^2\alpha_B^2}{\eta^2}
\right).
\end{equation}
This expression quantifies the measurement cost at
a prescribed matrix-element precision $\eta$,
rather than at a prescribed spectral accuracy
$\epsilon$.
Establishing the latter requires controlling the
propagation of statistical errors through the
spectral reconstruction procedure.

Alternatively, when the target precision
$\sigma_{\mathrm{cross}}$ is specified for the
normalized cross-Krylov matrix elements
$(A_R^{(r)})_{mn}/\alpha_A$, the corresponding
absolute precision of the unnormalized matrix
elements is
\begin{equation}
    \eta_r
    =
    \alpha_A\|B|r\rangle\|
    \sigma_{\mathrm{cross}}.
\end{equation}
For FTCQKD, the sufficient measurement budget
per cross-Krylov matrix element then scales as
\begin{equation}
    N_{\mathrm{shots}}^{(r,m,n)}
    =
    \mathcal O\left(
    \frac{1}{
    p_B^{(r)}\sigma_{\mathrm{cross}}^2}
    \right),
\end{equation}
where $p_B^{(r)}$ is defined in
Eq.~\eqref{eq:initial_state_success_probability}.
This distinction is particularly relevant when
comparing measurement requirements at fixed
normalized matrix-element precision across
different system sizes.

These considerations motivate our investigation of
the Chebyshev-based FTLM formulation with
overlap-matrix thresholding under fixed statistical
precision per normalized estimated quantity in
Sec.~\ref{sec:finite_sampling_robustness}.
In particular, we investigate whether accurate
spectral reconstruction can be achieved without
resolving exponentially small overlap eigenvalues.

The block-encoding normalization $\alpha_H \geq h$ does not change the Krylov subspaces, since $T_n(H/\alpha_H)$ is a polynomial of degree $n$ in $H$. In exact arithmetic the sufficient Krylov dimension of Theorem~\ref{thm:krylov_convergence} is therefore independent of $\alpha_H$. The normalization only compresses the spectrum of $H/\alpha_H$ into $[-h/\alpha_H, h/\alpha_H]$. This reduces the energy differences seen by the Chebyshev polynomials by a factor $\alpha_H/h$, which worsens the conditioning of the overlap matrices, and a statistical error on the Ritz energies of $H/\alpha_H$ is multiplied by $\alpha_H$ in physical units.

Finally, although the total measurement cost scales
linearly with the number $R$ of random reference
states for comparable per-state measurement costs,
stochastic trace estimation benefits from
increasingly favorable typicality properties at
high temperatures and large system sizes
\cite{Schnack2020,Schnack2020FiniteSize}.
This can substantially reduce the number of random
states required to achieve a prescribed statistical
accuracy.
\section{Numerical benchmarks}
\label{sec:numerical_benchmarks}

\subsection{Model and Dynamical Observable}
\label{sec:model}

To benchmark the proposed quantum formulation of FTLM,
we perform classical numerical simulations of the
finite-temperature optical conductivity of the
one-dimensional Hubbard Model.
This model provides a representative setting for
investigating dynamical correlation functions in
interacting quantum many-body systems.

The Hubbard Hamiltonian is given by
\begin{equation}
\begin{aligned}
H ={}&
-t \sum_{i,\sigma}
\left(
c_{i,\sigma}^{\dagger}c_{i+1,\sigma}
+\mathrm{H.c.}
\right) \\
&+ U\sum_i
\left(n_{i,\uparrow}-\frac{1}{2}\right)
\left(n_{i,\downarrow}-\frac{1}{2}\right),
\end{aligned}
\label{eq:hubbard_hamiltonian}
\end{equation}
where $c_{i,\sigma}^{\dagger}$ ($c_{i,\sigma}$)
creates (annihilates) an electron with spin $\sigma$
at site $i$, $n_{i,\sigma}=c_{i,\sigma}^{\dagger}
c_{i,\sigma}$ is the number operator, $t$ is the
nearest-neighbor hopping amplitude, and $U$ is the
on-site Coulomb repulsion.
We consider half filling with periodic boundary
conditions and set $t=1$ as the energy unit. Within the Kubo linear-response formalism
\cite{mahan2000many,coleman2015introduction}, the optical
conductivity is obtained from the finite-temperature
current-current correlation function, corresponding
to the choice $A=B=J$ in our general formulation,
where the paramagnetic current operator is given by
\begin{equation}
J =
it\sum_{i,\sigma}
\left(
c_{i,\sigma}^{\dagger}c_{i+1,\sigma}
-
c_{i+1,\sigma}^{\dagger}c_{i,\sigma}
\right).
\label{eq:hubbard_current}
\end{equation}
We set $\hbar=e=a=1$, where $a$ is the lattice
spacing, and express the optical conductivity
in units of $e^2/\hbar$ in lattice units.

\subsection{Convergence with Krylov Dimension
and Stochastic Sampling}
\label{sec:numerical_convergence}

We first investigate the convergence of the FTLM
approximation with respect to the Krylov subspace
dimension $M$ and the number of random reference
states $R$.
While the former provides a numerical assessment of
the theoretical convergence bound established in
Theorem~\ref{thm:krylov_convergence}, the latter
characterizes the statistical convergence of the
stochastic trace estimator. For this purpose, we employ the orthogonal Lanczos-based formulation. In exact arithmetic it coincides with classical FTLM, and we use it as the noiseless reference. Its quantum implementation with OQKD~\cite{rammal2026orthogonalquantumkrylovdiagonalisation} at the Krylov dimensions considered here would require large normalizations $\Lambda_n$ of the Lanczos polynomial, because the spectral measure of a random state is the density of states, which is small at the edges of the spectrum.
The Chebyshev-based formulation (FTCQKD) is investigated
in the following section
(Sec.~\ref{sec:robustness_scalability}),
with particular emphasis on its robustness against
finite-sampling errors and its measurement complexity.

\begin{figure}[t]
    \centering
    \includegraphics[
        width=\columnwidth,
        keepaspectratio
    ]{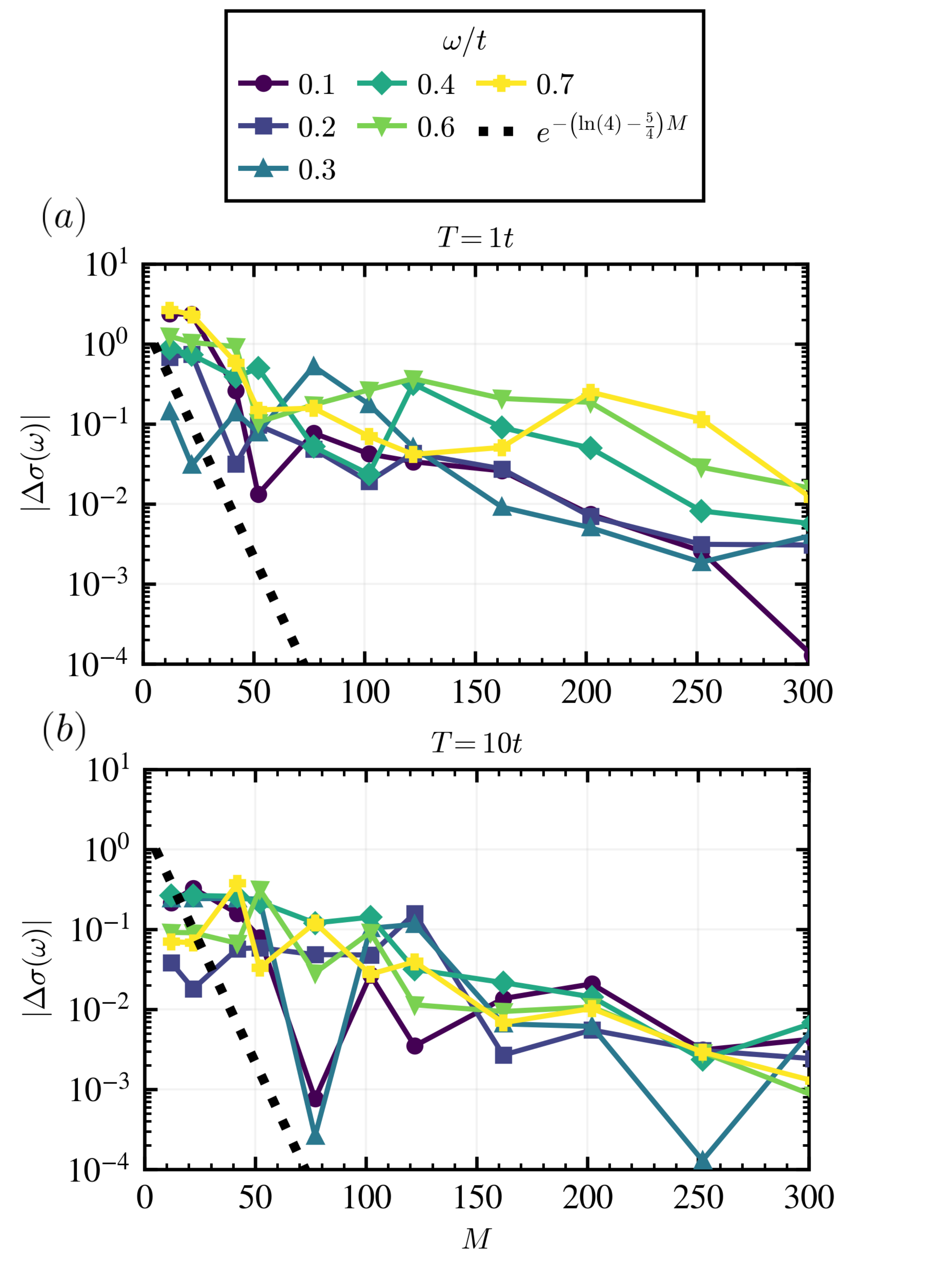}
    \caption{
    Frequency-resolved convergence of the classical
    finite-temperature Lanczos method (FTLM) for the
    optical conductivity of the one-dimensional Hubbard
    model with $N=8$ sites, interaction strength $U=2t$,
    half filling, and periodic boundary conditions.
    A Gaussian broadening of $\gamma=0.05t$ and
    $R=100$ diagonal-design random reference states
    are used throughout.
    The absolute spectral error with respect to exact
    diagonalization (ED), $|\Delta\sigma(\omega)|$,
    is shown as a function of the Krylov dimension $M$
    for different frequencies at (a) $T=t$ and
    (b) $T=10t$.
    The black dotted lines indicate the exponential
    reference decay
    $\exp[-(\ln(4)-5/4)M]$.}
    \label{fig:frequency_resolved_convergence}
\end{figure}To assess the convergence behavior predicted by
Theorem~\ref{thm:krylov_convergence}, we first
investigate the frequency-resolved absolute spectral
error,
\begin{equation}
|\Delta\sigma(\omega)|
=
\left|
\sigma_{M,R,T}(\omega)
-
\sigma_{\mathrm{ED},T}(\omega)
\right|,
\label{eq:frequency_resolved_error}
\end{equation}
where $\sigma_{M,R,T}(\omega)$ and
$\sigma_{\mathrm{ED},T}(\omega)$ denote the Krylov-based
and exact optical conductivities, respectively,
evaluated using the same spectral broadening.
While Theorem~\ref{thm:krylov_convergence} bounds
the systematic Krylov approximation error relative
to the exact stochastic estimator evaluated using
the same random reference states, the error measure
considered here provides a more comprehensive
assessment of the spectral accuracy, as it includes
both the systematic Krylov approximation error and
the statistical error arising from stochastic
trace estimation.
Figure~\ref{fig:frequency_resolved_convergence}
presents the convergence of the optical conductivity
at selected frequencies for two representative
temperatures, $T=t$ and $T=10t$.
Despite the nonmonotonic behavior at individual
frequencies, the spectral error exhibits an overall
rapid decrease with increasing Krylov dimension.
In particular, at relatively small $M$, several
frequency-resolved errors exhibit a decay comparable
to the exponential reference behavior
$\exp[-(\ln(4)-5/4)M]$,
obtained from the convergence analysis of
Theorem~\ref{thm:krylov_convergence}.
At larger Krylov dimensions, deviations from this
reference behavior become increasingly apparent,
as statistical fluctuations associated with the
finite number of random reference states may become
comparable to the systematic Krylov approximation
error.

These results are consistent with the theoretical
exponential convergence of the Krylov approximation
and illustrate the interplay between systematic
Krylov approximation errors and statistical errors
arising from stochastic trace estimation.
Furthermore, as indicated by
Theorem~\ref{thm:krylov_convergence},
the sufficient Krylov dimension is governed by
the ratios $\|H\|/\gamma$ and
$\|A\|\|B\|/(\gamma\epsilon)$, with the latter
entering logarithmically, as well as by the
inverse temperature.
This explains the relatively large values of $M$
needed for accurate spectral reconstruction at
the small broadening considered here
($\gamma=0.05t$).

\begin{figure*}[t]
    \centering
    \includegraphics[
        width=0.8\textwidth,
        keepaspectratio
    ]{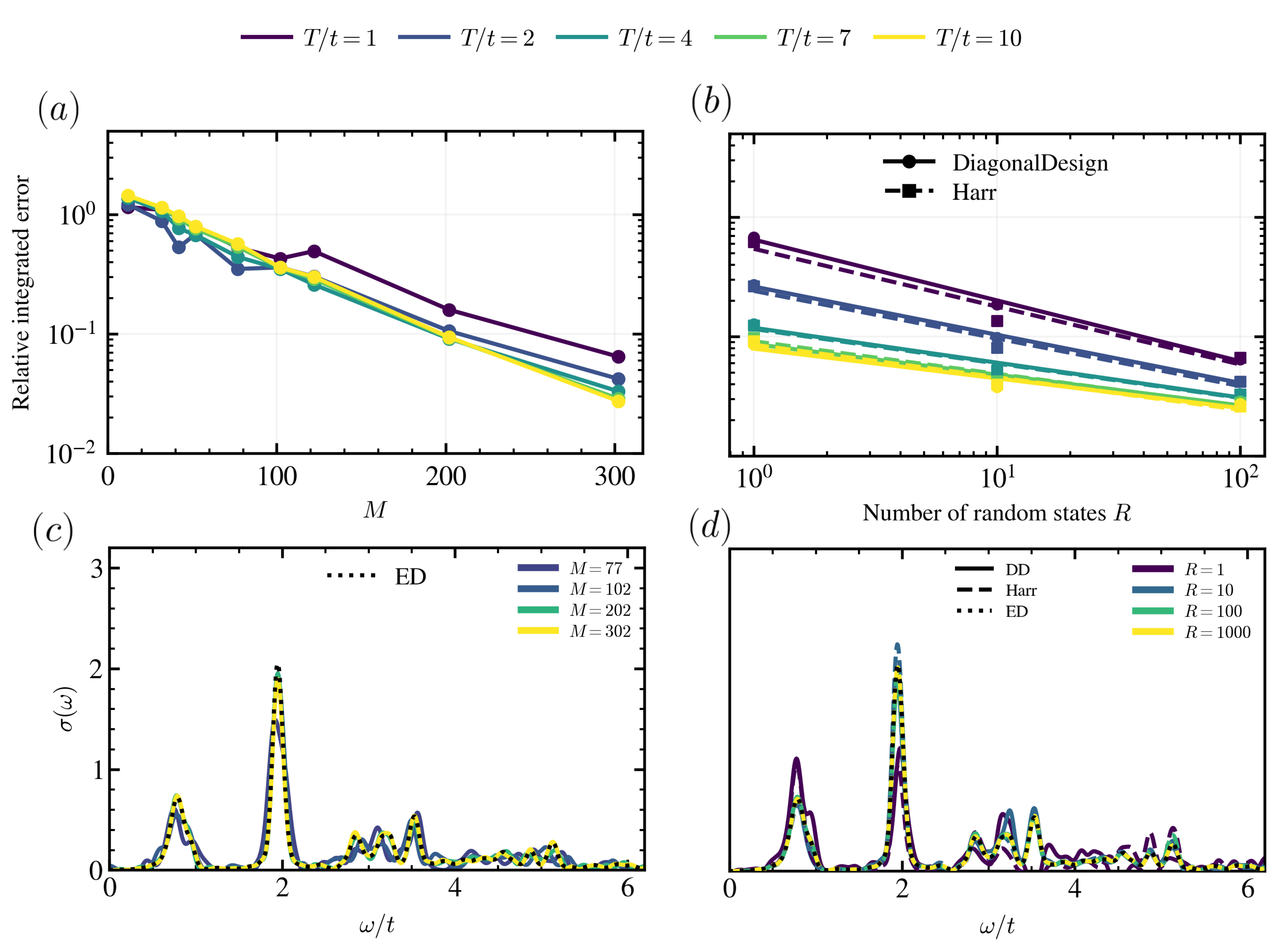}
    \caption{
    Convergence of the finite-temperature optical
    conductivity with respect to the Krylov dimension
    $M$ and the number of random reference states $R$
    for the one-dimensional Hubbard model with $N=8$
    sites, interaction strength $U=4t$, half filling,
    and periodic boundary conditions.
    A Gaussian broadening of $\gamma=0.05t$ is used
    throughout.
    (a) Relative integrated spectral error with respect
    to exact diagonalization (ED) as a function of $M$
    for different temperatures, using $R=100$
    diagonal-design random reference states.
    (b) Relative integrated spectral error as a function
    of $R$ at fixed $M=302$, comparing diagonal-design
    and Haar-random reference states.
    Symbols represent numerical results, while solid
    and dashed lines denote power-law fits for
    diagonal-design and Haar-random states, respectively.
    (c) Optical conductivity at $T=t$ for different
    Krylov dimensions $M=77,102,202,302$, using
    $R=100$ diagonal-design random reference states.
    (d) Optical conductivity at $T=t$ for different
    numbers of random reference states
    $R=1,10,100,1000$ at fixed $M=302$, comparing
    diagonal-design and Haar-random reference states.
    The black dotted lines in (c) and (d) represent
    the ED results.
    All calculations are performed in the absence of
    quantum measurement noise and overlap-matrix
    truncation.
    }
    \label{fig:temperature_M_R_convergence}
\end{figure*}

To complement the frequency-resolved analysis and
quantify the overall accuracy of the reconstructed
optical conductivity, we introduce the relative
integrated spectral error,
\begin{equation}
\epsilon(M,R,T)
=
\frac{
\displaystyle
\int_{\omega_{\min}}^{\omega_{\max}}
\left|
\sigma_{M,R,T}(\omega)
-
\sigma_{\mathrm{ED},T}(\omega)
\right|\,d\omega
}{
\displaystyle
\int_{\omega_{\min}}^{\omega_{\max}}
\left|
\sigma_{\mathrm{ED},T}(\omega)
\right|\,d\omega
},
\label{eq:relative_spectral_error}
\end{equation}
which accounts for deviations across the entire
frequency range rather than focusing on the error
at individual frequencies.
Related accuracy criteria for broadened spectral
densities have been considered in
Refs.~\cite{Roggero2020,Lin2016}.
In all numerical calculations, the spectral error
is evaluated over the frequency interval
$[\omega_{\min},\omega_{\max}]=[0,20t]$,
chosen to encompass the full range of relevant
transition energies. Through the optical conductivity sum rule, the integrated
spectral weight is related to the thermal expectation
value of the kinetic energy.
Under the conditions discussed in
Appendix~\ref{app:spectral_error_sum_rule},
the relative integrated spectral error therefore
provides an upper bound on the relative error in
the kinetic energy.
However, convergence of the total spectral weight
does not necessarily imply convergence of the
dynamical response, since different spectral
distributions may yield the same integrated weight.
Equation~\eqref{eq:relative_spectral_error}
thus provides a more stringent convergence criterion,
sensitive to both the total spectral weight and
its frequency distribution.

Figure~\ref{fig:temperature_M_R_convergence}
illustrates the systematic convergence with increasing
Krylov dimension $M$ and the statistical convergence
with increasing number of random reference states $R$
across different temperature regimes.
Three main observations emerge from these results. First, Figs.~\ref{fig:temperature_M_R_convergence}(a,c)
demonstrate the systematic improvement of the overall
spectral accuracy with increasing Krylov dimension $M$.
This behavior complements the frequency-resolved
convergence observed in
Fig.~\ref{fig:frequency_resolved_convergence},
showing that the reduction of the spectral error
is not restricted to individual frequencies but
extends across the spectrum.
At sufficiently large Krylov dimensions, higher
temperatures generally yield smaller spectral errors.
This behavior reflects the interplay between systematic
Krylov approximation errors and statistical fluctuations
arising from stochastic trace estimation.
As the systematic error decreases with increasing $M$,
the statistical contribution becomes increasingly relevant.

Second, Figs.~\ref{fig:temperature_M_R_convergence}(b,d)
show that the efficiently preparable diagonal-design
random states exhibit convergence properties comparable
to those of Haar-random states across the investigated
temperature range.
These results support their suitability for stochastic
trace estimation on quantum computers.
The power-law fits in
Fig.~\ref{fig:temperature_M_R_convergence}(b)
illustrate the systematic reduction of the spectral
error with increasing number of random reference
states, with comparable convergence behavior for
the two random-state ensembles.
At sufficiently large $R$, the improvement in spectral
accuracy may ultimately become limited by the residual
systematic error associated with the finite Krylov
dimension.

Third, the convergence with respect to stochastic
sampling exhibits a pronounced temperature dependence.
As shown in
Fig.~\ref{fig:temperature_M_R_convergence}(b),
the relative spectral error decreases substantially
with increasing temperature, such that a single
random reference state already provides a reasonable
approximation at high temperatures, whereas a
larger number of random reference states is required
at low temperatures. This behavior can be understood in terms of quantum
typicality, according to which statistical fluctuations
are suppressed as the effective thermal dimension
increases, which generally occurs with increasing
temperature and system size
\cite{Bartsch2009Typicality,Reimann2018Typicality,
Sugiura2013,Schnack2020,Schnack2020FiniteSize,
Heitmann2020,Heitmann2022Typicality}.
Consequently, fewer random reference states may be
required to achieve a prescribed statistical accuracy
in larger many-body systems, even at fixed temperature.
Conversely, at low temperatures, the thermal trace
is dominated by a smaller number of low-energy
eigenstates, resulting in less favorable typicality
properties and greater sensitivity to the choice
of random reference states. The reduced statistical accuracy at very low temperatures
is a known limitation of conventional FTLM, which
has motivated the development of low-temperature
Lanczos formulations~\cite{Aichhorn2003},
while in the high-temperature regime,
the microcanonical Lanczos method provides an
alternative approach to the evaluation of
dynamical correlations~\cite{Long2003}.
The proposed quantum framework is primarily motivated
by the investigation of dynamical properties in the
low- and intermediate-temperature regimes, where the
temperature is comparable to or smaller than the
characteristic microscopic energy scales entering
the Hamiltonian. Taken together, these results highlight the complementary
roles of the Krylov dimension and stochastic sampling
in determining the accuracy of the reconstructed optical
conductivity: increasing $M$ reduces the systematic
Krylov approximation error, while increasing $R$
suppresses statistical fluctuations.

However, translating these favorable convergence
properties into an efficient quantum algorithm
requires controlling the measurement resources
needed to construct the projected matrices.
In the following section, we investigate whether
the accuracy of the Chebyshev-based reconstruction
can be systematically improved with increasing
Krylov dimension under a fixed measurement budget
per estimated quantity, despite the potentially
severe ill-conditioning of the overlap matrices.
\section{Robustness and scalability of
Chebyshev-based quantum FTLM}
\label{sec:robustness_scalability}
\begin{figure*}[t]
    \centering
    \includegraphics[
        width=0.98\textwidth,
        keepaspectratio
    ]{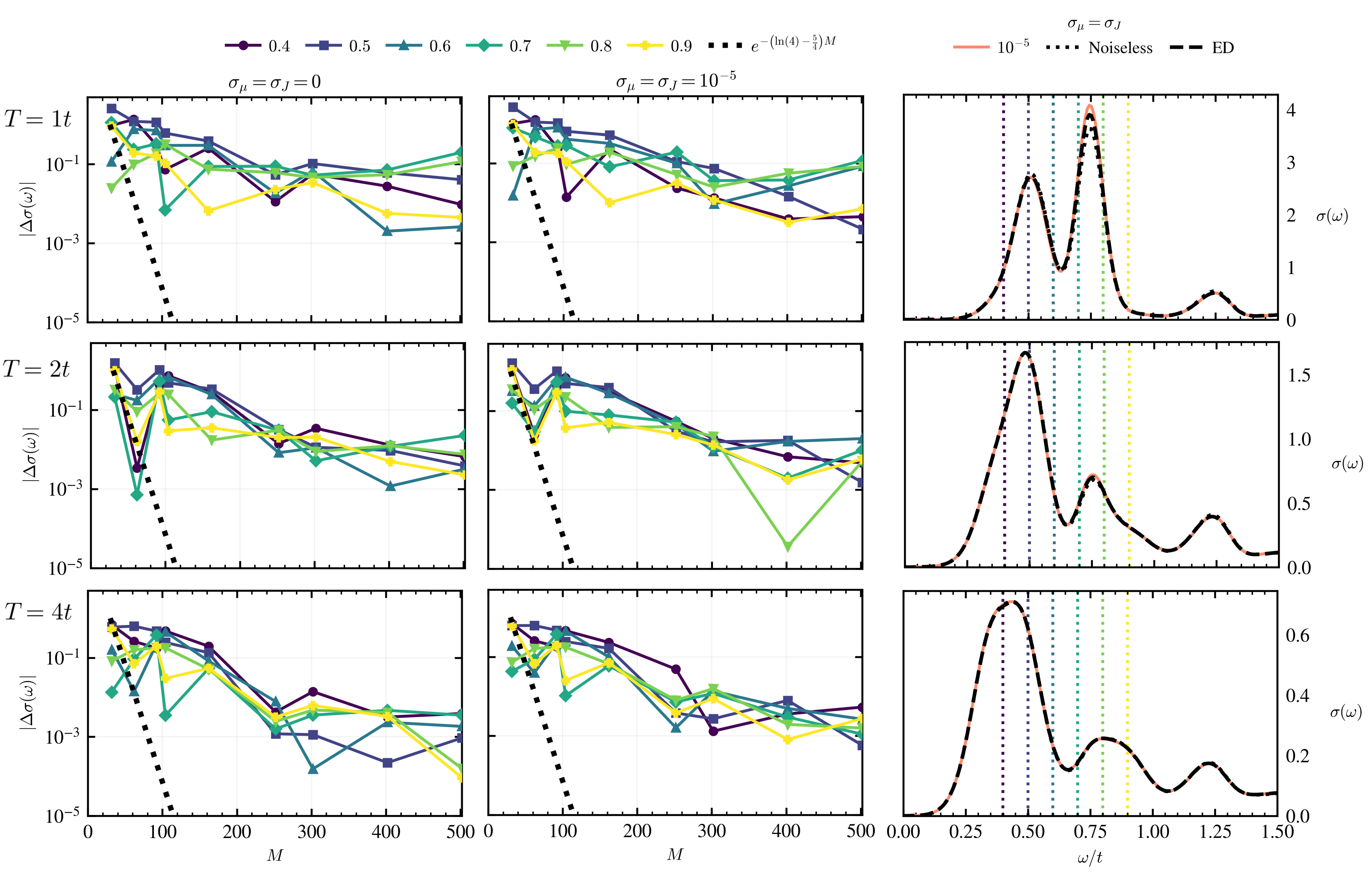}
    \caption{
Robustness of the Chebyshev-based quantum
finite-temperature Lanczos method against
finite-sampling errors for the eight-site
one-dimensional Hubbard model at half filling
with periodic boundary conditions, $U=2t$,
and Gaussian broadening $\gamma=0.05t$.
The rows correspond to temperatures
$T/t=1$, $2$, and $4$, respectively.
The left and middle columns show the absolute
frequency-resolved spectral error
$|\Delta\sigma(\omega)|=
|\sigma_{\mathrm{FTCQKD}}(\omega)
-\sigma_{\mathrm{ED}}(\omega)|$
as a function of the Krylov dimension $M$,
in the absence of sampling errors and for
$\sigma_\mu=\sigma_J=10^{-5}$, respectively.
The black dotted lines indicate the exponential
reference decay $e^{-(\ln(4)-5/4)M}$.
The right column compares the corresponding
optical conductivity spectra obtained with
$M=502$ against exact diagonalization (ED).
The vertical dotted lines indicate the selected
frequencies, using the same color coding as
in the convergence plots.
All results are obtained using $R=100$
diagonal-design random reference states and
a relative overlap-matrix threshold
$\delta=10^{-5}$.
    }
    \label{fig:chebyshev_noise_convergence}
\end{figure*}
\subsection{Robustness against finite-sampling errors}
\label{sec:finite_sampling_robustness}

Achieving computational efficiency in the early
fault-tolerant regime requires not only limiting the
quantum circuit depth but also controlling the statistical
errors arising from a finite number of measurements.
Such errors can significantly compromise the accuracy
of quantum algorithms, particularly when the measured
quantities enter ill-conditioned classical post-processing
procedures~\cite{Epperly2022,Lee2024,Lee2025,Kirby2024Errors}.
In this context, we investigate whether the favorable
convergence properties of FTLM established above
are preserved in the Chebyshev-based quantum formulation
(FTCQKD) when the projected matrices are constructed from
measurements of finite precision. In particular, we
examine whether increasing the Krylov dimension can
systematically improve the accuracy of the reconstructed
dynamical response without increasing the measurement
precision of the individual estimated quantities.

\subsubsection{Noise model and overlap-matrix regularization}
\label{sec:noise_model}

To simulate finite-sampling errors, we introduce
independent Gaussian perturbations into the quantities
estimated on the quantum computer, namely the
Chebyshev moments associated with the two Krylov
subspaces and the normalized cross-Krylov current
matrix elements.

For each random reference state, the noisy Chebyshev
moments are constructed as
\begin{equation}
    \widehat{\mu}_k
    =
    \mu_k+\sigma_\mu\xi_k,
    \qquad
    \xi_k\sim\mathcal{N}(0,1),
    \quad k\geq 1,
\end{equation}
with an analogous expression for the moments
$\widetilde{\mu}_k$ associated with the second
Krylov subspace.
The zeroth moments are kept exact,
$\widehat{\mu}_0=\widehat{\widetilde{\mu}}_0=1$,
by normalization.

Similarly, the normalized cross-Krylov current
matrix elements are perturbed according to
\begin{equation}
    \widehat{\mathcal{J}}_{mn}
    =
    \mathcal{J}_{mn}
    +
    \frac{\sigma_J}{\sqrt{2}}
    \left(
        \xi_{mn}^{(1)}
        +i\xi_{mn}^{(2)}
    \right),
\end{equation}
where $\xi_{mn}^{(1)}$ and $\xi_{mn}^{(2)}$
are independent standard Gaussian random variables.

Here, $\mathcal{J}_{mn}$ denotes the cross-Krylov
current matrix element between the two Krylov bases,
normalized by $\alpha_J$, for which we adopt
$\alpha_J=\|J\|$ in the numerical simulations.
The physical current matrix elements are recovered
by multiplication by $\alpha_J$, while the factor
$\|J|r\rangle\|$, which can be inferred from the
postselection success probability, is incorporated
separately into the transition weights and assumed
to be known exactly in the numerical simulations. The noise model therefore characterizes the
statistical precision of the normalized cross-Krylov
matrix elements, independently of the measurement
protocol employed to estimate them.

Importantly, the overlap and projected Hamiltonian
matrices are constructed from the same noisy
Chebyshev moments, preserving the algebraic relations
between their matrix elements.
The statistical perturbations are therefore introduced
at the level of the independently estimated quantities,
rather than directly into the individual entries
of the projected matrices.
Further details of the noise model are provided in
Appendix~\ref{app:finite_sampling_noise}.

The resulting generalized eigenvalue problems are
regularized using the thresholding procedure described
above.
Specifically, for each overlap matrix, only eigenvectors
associated with eigenvalues satisfying
\begin{equation}
    s_i>\delta s_{\max}
\end{equation}
are retained, where $s_{\max}$ denotes the largest
eigenvalue of the corresponding overlap matrix and
$\delta$ is a prescribed relative threshold.

Recent studies have proposed statistically motivated
criteria for selecting the retained Krylov rank
in ground-state energy estimation~\cite{Jain2026STAIR},
as well as alternative variational regularization
strategies~\cite{Perrin2026Regularization}.
In practice, the regularization threshold should
suppress overlap eigenvalues that cannot be reliably
resolved within the statistical uncertainty of the
estimated quantities.

Rather than optimizing the threshold for each Krylov
dimension, we investigate the convergence of the
dynamical response under fixed noise amplitudes
and a fixed relative threshold.
Specifically, we adopt the representative values
$\delta=\sigma_\mu=\sigma_J=10^{-5}$
in the noisy calculations, while retaining the
same regularization threshold in the noiseless
calculations. The number of random reference
states and the spectral broadening are also
kept fixed within each convergence analysis.

\subsubsection{Spectral convergence under fixed measurement precision}
\label{sec:fixed_precision_convergence}

\begin{figure*}[t]
    \centering
    \includegraphics[
        width=0.8\textwidth,
        keepaspectratio
    ]{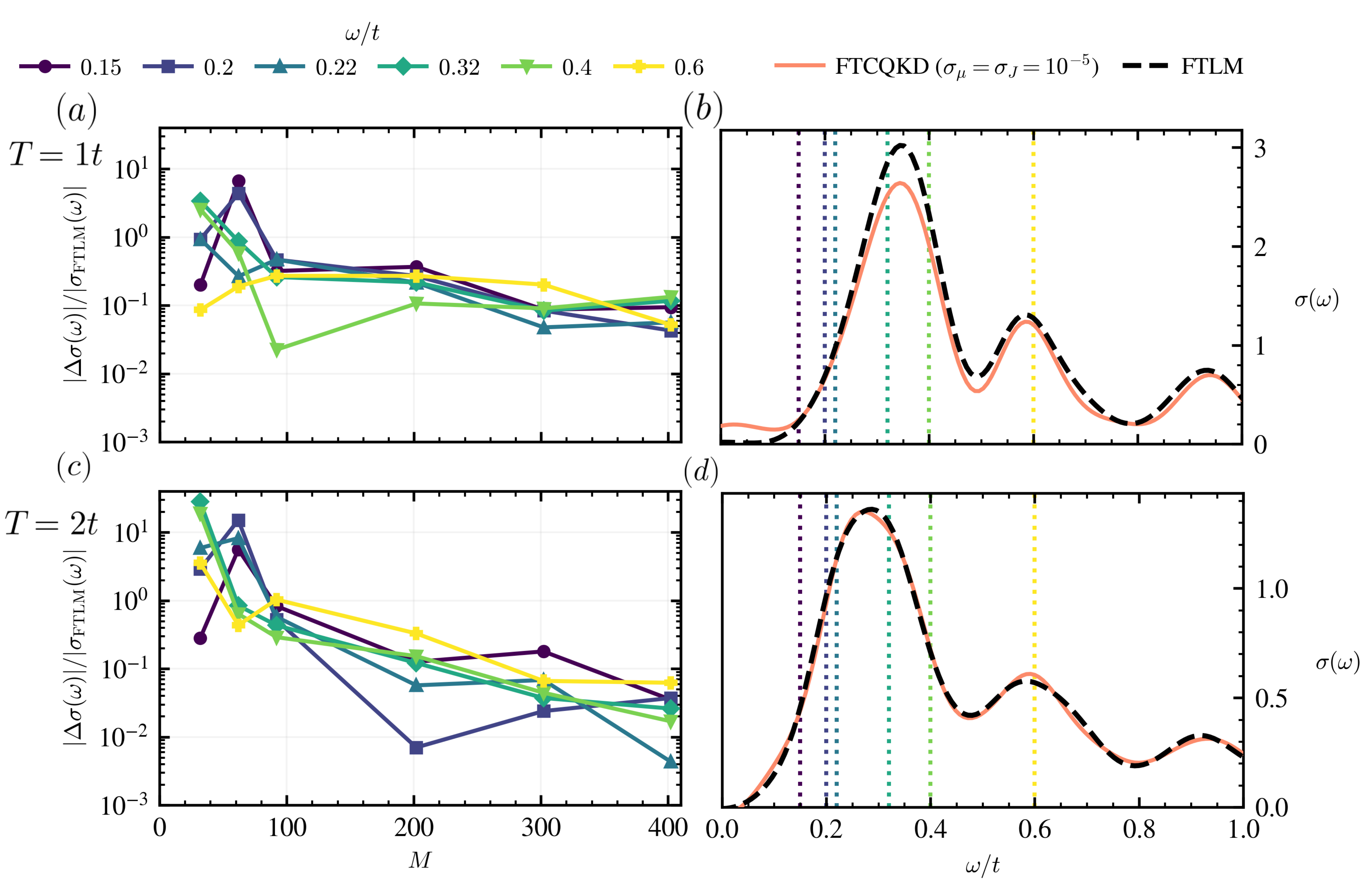}
\caption{
Robustness of the Chebyshev-based quantum
FTLM formulation against finite-sampling errors
for the twelve-site one-dimensional Hubbard
model with $U=2t$.
(a,c) Relative frequency-resolved spectral
error with respect to the classical FTLM
results,
$|\Delta\sigma(\omega)|/
|\sigma_{\mathrm{FTLM}}(\omega)|$,
as a function of the Krylov dimension $M$
for selected frequencies at temperatures
$T=t$ and $T=2t$, respectively.
(b,d) Corresponding optical conductivity
spectra obtained using the Chebyshev-based
formulation in the presence of finite-sampling
errors with $\sigma_\mu=\sigma_J=10^{-5}$
(solid orange lines), compared with the
classical FTLM results (dashed black lines).
The vertical dotted lines indicate the
frequencies at which the relative spectral
errors are evaluated, with colors matching
those in panels (a) and (c).All calculations are performed at half filling with
periodic boundary conditions, using a Gaussian
broadening $\gamma=0.05t$, $R=10$ diagonal-design
random reference states, and a relative overlap-matrix
threshold $\delta=10^{-5}$.}
    \label{fig:chebyshev_noise_convergence_N12}
\end{figure*}
We first investigate the robustness of the
Chebyshev-based formulation for the eight-site
Hubbard model, for which exact diagonalization
provides a reference for the reconstructed
optical conductivity.

Figure~\ref{fig:chebyshev_noise_convergence}
presents the frequency-resolved spectral error
as a function of the Krylov dimension at three
representative temperatures, both in the absence
and presence of finite-sampling errors. In contrast to the orthogonal Lanczos-based
formulation investigated in
Sec.~\ref{sec:numerical_convergence}, the
Chebyshev-based reconstruction involves
overlap-matrix regularization.
Consequently, even in the absence of measurement
noise, the spectral convergence can be affected
by the removal of Krylov directions associated
with small overlap eigenvalues. At small Krylov dimensions, the spectral error
decreases rapidly at several of the investigated
frequencies, exhibiting behavior qualitatively
consistent with the exponential reference decay
associated with the convergence analysis of
Theorem~\ref{thm:krylov_convergence}. At larger Krylov dimensions, deviations from
this reference behavior become increasingly
apparent.
These deviations may arise from the combined
influence of stochastic trace estimation,
overlap-matrix regularization, and, in the noisy
calculations, finite-sampling errors. Nevertheless, introducing finite-sampling errors
with $\sigma_\mu=\sigma_J=10^{-5}$ does not
qualitatively alter the overall convergence
behavior observed in the noiseless calculations.
Although the frequency-resolved convergence
is nonmonotonic, increasing the Krylov dimension
generally improves the spectral accuracy over
the investigated range. This observation is further supported by the
optical conductivity spectra shown in the right
column of
Fig.~\ref{fig:chebyshev_noise_convergence}.
The noisy and noiseless reconstructions remain
comparable and reproduce the main spectral
features of the exact results across the
investigated temperature regimes.

These results indicate that accurate reconstruction
of the dynamical response does not necessarily
require resolving the smallest eigenvalues of
the overlap matrices.
This behavior can be partly understood from the
scaling of the retained Krylov dimension.
As shown in Appendix~\ref{app:retained_dimension},
under appropriate conditions on the overlap
spectrum and statistical perturbations, the
retained Krylov dimension satisfies
\begin{equation}
    M_{\mathrm{ret}}=\Theta(M).
\end{equation}
Thus, overlap-matrix thresholding and finite-sampling
errors need not induce premature saturation of the
effective Krylov dimension.
Although this scaling alone does not guarantee
spectral convergence, it provides a theoretical
argument for why increasing the Krylov dimension
can remain beneficial under fixed regularization.

\subsubsection{Robustness with increasing system size}
\label{sec:larger_systems}

To investigate whether the robustness observed
above persists for larger interacting systems,
we next consider a twelve-site Hubbard chain.
For this system, the Chebyshev-based quantum
formulation is benchmarked against the classical
orthogonal Lanczos-based FTLM formulation. We quantify the frequency-resolved agreement
between the two formulations using the relative
spectral deviation
\begin{equation}
    \epsilon_{\omega}(M)
    =
    \frac{
        \left|
        \sigma_{\mathrm{FTCQKD}}(\omega)
        -
        \sigma_{\mathrm{FTLM}}(\omega)
        \right|
    }{
        \left|
        \sigma_{\mathrm{FTLM}}(\omega)
        \right|
    },
    \label{eq:relative_frequency_resolved_error}
\end{equation}
\begin{figure}[!t]
    \centering
    \includegraphics[
        width=\columnwidth,
        keepaspectratio
    ]{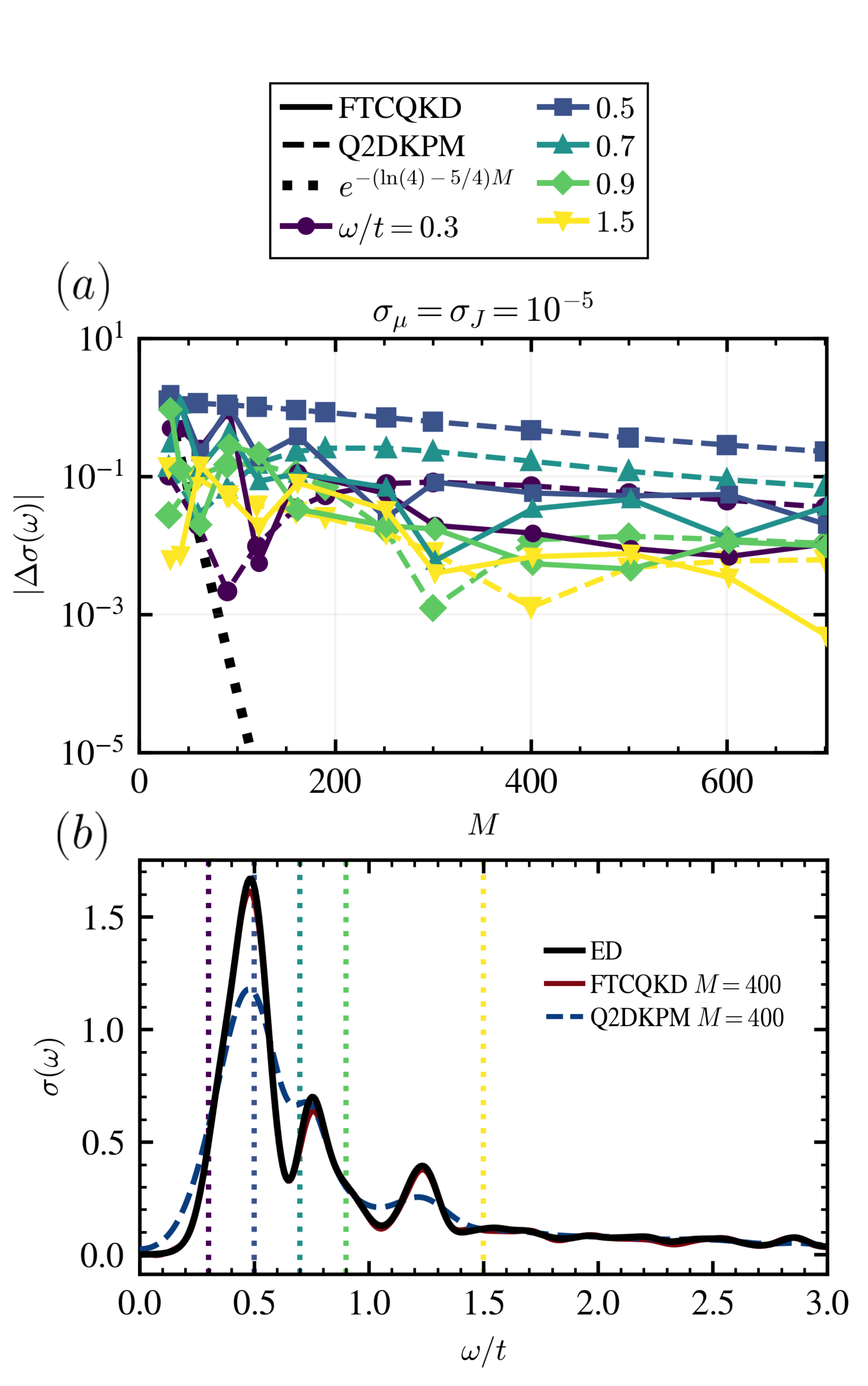}
    \caption{
    Comparison between FTCQKD and Q2DKPM in the
    presence of finite-sampling errors for the
    eight-site one-dimensional Hubbard model at
    half filling with periodic boundary conditions,
    $U=2t$, and $T=2t$.
    (a) Absolute frequency-resolved spectral error
    $|\Delta\sigma(\omega)|$ with respect to exact
    diagonalization as a function of $M$.
    Solid lines with circles and dashed lines with
    crosses correspond to FTCQKD and Q2DKPM,
    respectively.
    The black dotted line indicates the exponential
    reference decay $e^{-(\ln(4)-5/4)M}$.
    (b) Corresponding optical conductivity spectra
    obtained with $M=400$ for both formulations.
    The vertical dotted lines indicate the selected
    frequencies, with colors matching those in
    panel (a).
    Both formulations employ $R=10$ diagonal-design
random reference states and noise amplitudes
$\sigma_\mu=\sigma_J=10^{-5}$.
A Gaussian broadening of $\gamma=0.05t$ is applied
to all spectra, and the relative overlap-matrix
threshold for FTCQKD is $\delta=10^{-5}$.
    }
    \label{fig:FTCQKD_Q2DKPM_comparison}
\end{figure}
evaluated at selected frequencies for which
the reference conductivity is nonzero.

Figures~\ref{fig:chebyshev_noise_convergence_N12}(a,c)
show the evolution of this quantity with increasing
Krylov dimension at temperatures $T=t$ and $T=2t$,
using the same noise amplitudes
$\sigma_\mu=\sigma_J=10^{-5}$ as in the
eight-site benchmark. Despite the substantial increase in the Hilbert
space dimension, the relative spectral deviations
generally decrease with increasing Krylov dimension.
The corresponding optical conductivity spectra,
shown in
Figs.~\ref{fig:chebyshev_noise_convergence_N12}(b,d),
also exhibit good agreement with the classical
FTLM results, particularly at the higher
temperature. These results provide further numerical evidence
that the robustness of the Chebyshev-based
formulation is not restricted to the smallest
system considered.
In particular, improved agreement with the
classical FTLM reference remains achievable
with increasing Krylov dimension without
requiring higher statistical precision of the
normalized estimated quantities than in the
eight-site benchmark. Although this comparison does not establish
the asymptotic dependence of the required
measurement precision on the physical system
size, it demonstrates the persistence of the
observed robustness for a larger interacting
many-body system.

\subsubsection{Comparison with the quantum two-dimensional
kernel polynomial method}
\label{sec:comparison_Q2DKPM}

To further assess the performance of the
Chebyshev-based Krylov reconstruction, we compare
it with a direct quantum formulation of the
two-dimensional kernel polynomial method (Q2DKPM),
inspired by the classical approach
of Ref.~\cite{Weisse2006}. Both formulations exploit the same cross-Krylov
current matrix elements to extract spectral
information about the Hamiltonian and the current
operator. Specifically, the two-dimensional
Chebyshev moments required by Q2DKPM are obtained as
\begin{align}
    \mu_{mn}^{(r)}
    &=
    \langle r|
    T_m(\bar H)J T_n(\bar H)J
    |r\rangle
    \nonumber\\
    &=
    \|J|r\rangle\|
    \langle r|
    T_m(\bar H)J T_n(\bar H)
    |\widetilde r\rangle,
    \label{eq:Q2DKPM_cross_moments}
\end{align}
where $|\widetilde r\rangle=J|r\rangle/\|J|r\rangle\|$.
Consequently, these moments can be obtained directly
from the cross-Krylov matrix elements estimated
in FTCQKD, without requiring additional
cross-current measurements. However, the two formulations differ in the
classical reconstruction of the dynamical response.
Rather than constructing and diagonalizing the
projected Hamiltonians, Q2DKPM directly reconstructs
the two-dimensional current spectral density
through the truncated Chebyshev expansion
\begin{equation}
    \mathcal{J}_M(x,y)
    =
    \frac{
    \displaystyle
    \sum_{m,n=0}^{M-1}
    h_m h_n g_m g_n
    \overline{\mu}_{mn}
    T_m(x)T_n(y)
    }{
    \pi^2\sqrt{1-x^2}\sqrt{1-y^2}
    },
    \label{eq:Q2DKPM_reconstruction}
\end{equation}
where $h_m=2-\delta_{m0}$, $g_m$ denotes the
Jackson kernel coefficients, and
\begin{equation}
    \overline{\mu}_{mn}
    =
    \frac{1}{2R}
    \sum_{r=1}^{R}
    \operatorname{Re}
    \left[
    \mu_{mn}^{(r)}+\mu_{nm}^{(r)}
    \right]
\end{equation}
denotes the symmetrized stochastic trace estimate.
The finite-temperature optical conductivity is
subsequently obtained by thermal integration of
the reconstructed current spectral density, with
the partition function evaluated directly from
the Chebyshev moments of the initial reference
states.

Unlike FTCQKD, this reconstruction does not
require solving generalized eigenvalue problems
or regularizing ill-conditioned overlap matrices.
The comparison therefore allows us to assess
whether the additional classical processing
involved in the Krylov-based formulation provides
advantages in spectral accuracy and robustness
against finite-sampling errors. For this purpose, we compare the two formulations
at comparable polynomial orders and identical
noise amplitudes $\sigma_\mu$ and $\sigma_J$,
thereby maintaining the same statistical precision
for the common estimated quantities.

\raggedbottom
The comparison presented in
Fig.~\ref{fig:FTCQKD_Q2DKPM_comparison}
highlights a trade-off between spectral resolution
and numerical stability.
As shown in panel (a), FTCQKD generally achieves
smaller spectral errors than Q2DKPM at fixed
statistical precision, although its convergence
with increasing $M$ is not necessarily monotonic
in the presence of measurement noise.
This difference is further illustrated in panel (b),
where FTCQKD reproduces the ED spectrum more
accurately, particularly around the dominant
spectral peaks. By avoiding the construction and regularization
of overlap matrices, Q2DKPM circumvents the numerical
instabilities associated with generalized eigenvalue
problems and may therefore be less sensitive to
statistical errors.
At finite polynomial order, however, its spectral
resolution is limited by the intrinsic smoothing
introduced by the kernel polynomial reconstruction,
a well-known effect in KPM calculations of spectral
densities and dynamical correlation functions
\cite{Weisse2006}.

\section{Conclusion}
\label{sec:conclusion}

We have introduced a two-subspace quantum Krylov
framework for evaluating finite-temperature dynamical
correlation functions of interacting quantum many-body
systems, inspired by the classical finite-temperature
Lanczos method (FTLM).
The proposed approach avoids explicit thermal-state
preparation and physical real-time evolution, enabling
the reconstruction of the full temperature, time, and
frequency dependence from a single set of quantum
measurements.

We have established explicit convergence bounds for
Gaussian-broadened dynamical correlation functions,
demonstrating at least exponential convergence of the
systematic spectral error with increasing Krylov dimension.
These bounds establish an at most logarithmic scaling
of the sufficient quantum query depth with the inverse
systematic spectral accuracy at fixed physical parameters,
assuming exact matrix-element estimation and no
additional subspace truncation.

Numerical benchmarks for the one-dimensional Hubbard
model support the theoretical convergence analysis
and demonstrate the favorable typicality properties
of efficiently preparable diagonal-design random states
at high temperatures.
Importantly, the Chebyshev-based formulation exhibits
robustness against finite-sampling errors, with spectral
accuracy improving with increasing Krylov dimension
under fixed measurement precision and overlap-matrix
regularization threshold.
The comparison with the quantum two-dimensional kernel
polynomial method further illustrates the potential
advantages of Krylov-based spectral reconstruction.

Although establishing the asymptotic measurement
complexity at a prescribed spectral accuracy remains
an open question, the availability of systematically
improvable methods that do not rely on uncontrolled
physical approximations is of particular importance
for understanding strongly correlated systems.
In this context, our findings highlight the potential
of quantum Krylov methods for investigating
finite-temperature dynamical properties on early
fault-tolerant quantum computers.
\raggedbottom
\begin{acknowledgments}
This work was supported in part by the Maison du Quantique de
Nouvelle-Aquitaine ``HybQuant'', as part of the HQI initiative and France 2030, under the French National Research Agency (ANR) grant ANR-22-PNCQ-0002 and the PEPR Quantique under Grant No. ANR-23-PETQ-0006.

\emph{Use of AI tools.}---Claude (Anthropic; Opus~5.5 and Fable~5.2) was used to assist with code development, numerical and algebraic checks, figure preparation, literature review, and the drafting and editing of the manuscript. All AI-assisted material was reviewed and revised by the
authors.
\end{acknowledgments}

\bibliographystyle{apsrev4-2}
\bibliography{Biblio2}

\appendix
\section{Quantum circuits for FTCQKD and FTOQKD}
\label{app:quantum_circuits}

In this Appendix, we describe the quantum protocols
required for the preparation of the initial Krylov
states and the estimation of cross-Krylov matrix
elements. These protocols apply to both FTCQKD and
FTOQKD, independently of the particular polynomial
basis used to construct the Krylov subspaces.

\subsection{Initial-state preparation}
\label{app:initial_state_preparation}

For each normalized random reference state $|r\rangle$,
the two Krylov subspaces are generated from the
initial states
\begin{equation}
    |r\rangle,
    \qquad
    |\widetilde r\rangle
    =
    \frac{B|r\rangle}{\|B|r\rangle\|}.
\end{equation}

The random reference states are sampled from an
ensemble satisfying
\begin{equation}
    \mathbb E_r[|r\rangle\langle r|]
    =
    \frac{I}{\mathcal D},
\end{equation}
which ensures unbiased stochastic estimation of
normalized traces.

In particular, diagonal state designs provide an
efficient alternative to Haar-random states
\cite{Shen2026DiagonalDesign}.

When $B$ is unitary, the second initial state can
be prepared deterministically by applying $B$ to
the reference state. For a general nonunitary
operator, we assume access to a block encoding
$U_B$ satisfying
\begin{equation}
    (\langle 0^{a_B}|\otimes I)
    U_B
    (|0^{a_B}\rangle\otimes I)
    =
    \frac{B}{\alpha_B},
\end{equation}
where $\alpha_B\geq\|B\|$.

Applying $U_B$ to the initial state gives
\begin{equation}
    U_B|0^{a_B}\rangle|r\rangle
    =
    |0^{a_B}\rangle
    \frac{B|r\rangle}{\alpha_B}
    +
    |\Phi_\perp^{(r)}\rangle,
\end{equation}
where $|\Phi_\perp^{(r)}\rangle$ has no support
on the all-zero ancillary state.

Postselecting the ancillary register onto
$|0^{a_B}\rangle$ prepares $|\widetilde r\rangle$
with success probability
\begin{equation}
    p_B^{(r)}
    =
    \frac{\langle r|B^\dagger B|r\rangle}
    {\alpha_B^2}.
    \label{eq:app_initial_state_probability}
\end{equation}

The normalization factor entering the transition
weights can therefore be obtained from
\begin{equation}
    \|B|r\rangle\|
    =
    \alpha_B\sqrt{p_B^{(r)}}.
\end{equation}

The expected number of preparation attempts scales
as $\mathcal O(1/p_B^{(r)})$, which can be reduced
to $\mathcal O(1/\sqrt{p_B^{(r)}})$ using amplitude
amplification, provided coherent access to the
state-preparation circuit and its inverse is available.

Importantly, the preparation probability does not
contain an explicit dependence on the Hilbert-space
dimension. Nevertheless, its scaling with the physical
system size depends on the observable, its block-encoding
normalization, and the reference state.

For the current operator $J$ of the periodic Hubbard
chain at half filling, in the sector
$N_\uparrow=N_\downarrow=N/2$, one obtains
\begin{equation}
    \frac{\operatorname{Tr}(J^2)}{\mathcal D}
    =
    t^2\frac{N^2}{N-1}.
\end{equation}
This expression follows from counting the allowed
nearest-neighbor hopping processes within the
fixed-particle-number sector.
Consequently, for an isotropic ensemble of random
reference states,
\begin{equation}
    \sqrt{\mathbb E_r[\|J|r\rangle\|^2]}
    =
    |t|\frac{N}{\sqrt{N-1}}
    \underset{N\to\infty}{\sim}
    |t|\sqrt{N}.
\end{equation}
Adopting the Pauli-LCU block-encoding normalization
$\alpha_J=2|t|N$, the average preparation success
probability becomes
\begin{equation}
    \mathbb E_r[p_J^{(r)}]
    =
    \frac{1}{4(N-1)}.
\end{equation}

\begin{figure*}[t]
    \centering
    \includegraphics[width=0.85\textwidth]{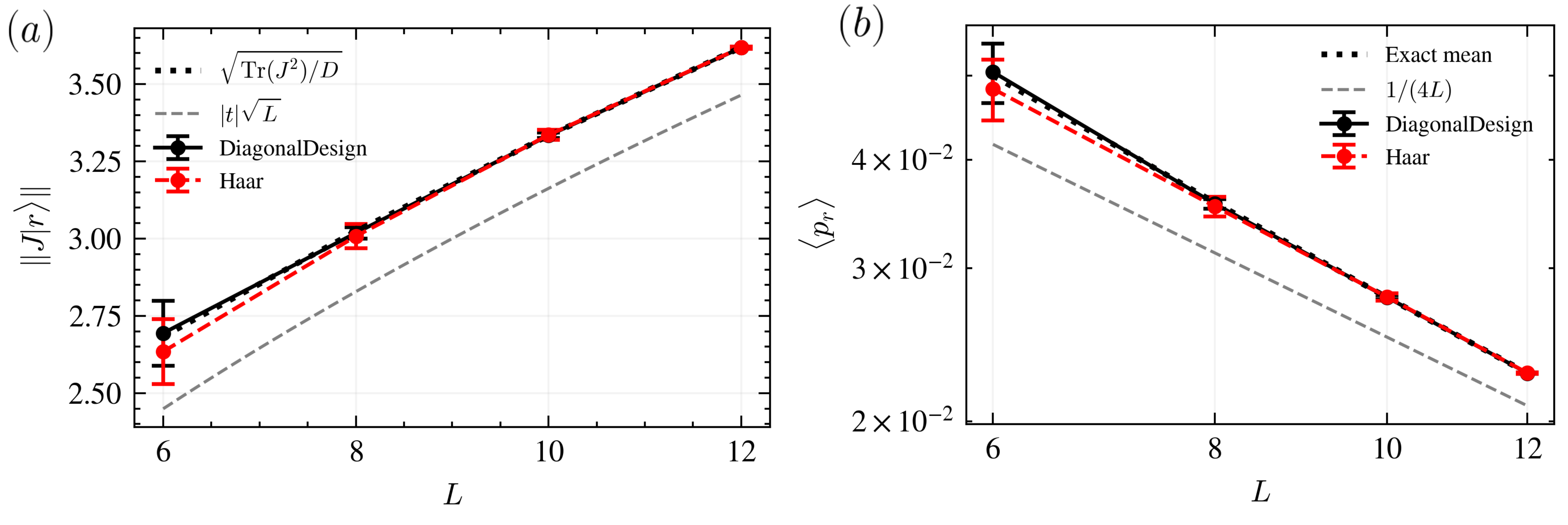}
    \caption{
    System-size dependence of the preparation of the
    current-generated reference state for the
    one-dimensional Hubbard model at half filling
    with periodic boundary conditions.
    (a) Norm $\|J|r\rangle\|$ as a function of the
    physical system size $N$.
    (b) Postselection success probability
    $p_J^{(r)}=\|J|r\rangle\|^2/\alpha_J^2$,
    adopting the Pauli-LCU normalization
    $\alpha_J=2|t|N$.
    Symbols and error bars denote the sample means
    and standard deviations obtained using $R=10$
    diagonal-design and Haar-random reference states.
    The black dotted lines indicate the analytical
    root-mean-square norm and average success probability,
    respectively, while the gray dashed lines denote
    their asymptotic scaling behaviors
    $|t|\sqrt{N}$ and $1/(4N)$.
    }
    \label{fig:current_state_preparation}
\end{figure*}

Figure~\ref{fig:current_state_preparation} illustrates
these scaling properties for both diagonal-design
and Haar-random reference states.
The numerical results exhibit decreasing fluctuations
with increasing system size, supporting the
representative character of the ensemble-averaged
success probability.
For typical reference states with comparable success
probabilities, the expected preparation overhead
therefore scales linearly with the physical system size.

If $B|r\rangle=0$, the corresponding contribution
to the correlation-function numerator vanishes
identically.

\subsection{Quantum measurement of cross-Krylov
matrix elements}
\label{app:cross_krylov_measurement}

The Krylov basis vectors can generally be expressed
as
\begin{align}
    |q_m^{(r)}\rangle
    &=
    P_m^{(r)}(H)|r\rangle,
    \\
    |\widetilde q_n^{(r)}\rangle
    &=
    \widetilde P_n^{(r)}(H)
    |\widetilde r\rangle.
\end{align}

For FTCQKD, the generating polynomials correspond
to Chebyshev polynomials of the normalized
Hamiltonian. For FTOQKD, they correspond to the
state-dependent polynomials generating the
orthogonal Krylov basis.

The cross-Krylov matrix elements required for the
reconstruction of the transition weights are
\begin{align}
    [A_K^{(r)}]_{mn}
    &=
    \langle q_m^{(r)}|
    A
    |\widetilde q_n^{(r)}\rangle
    \nonumber\\
    &=
    \langle r|
    (P_m^{(r)})^\dagger
    A\widetilde P_n^{(r)}
    |\widetilde r\rangle.
    \label{eq:app_cross_krylov_element}
\end{align}

We consider two alternative measurement protocols
based on generalized Hadamard tests.

\subsubsection{Measurement with coherent preparation
of the two initial states}

Assume that block encodings of $P_m^{(r)}$,
$\widetilde P_n^{(r)}$, and $A$ are available,
with respective normalization factors
$\alpha_m^{(r)}$, $\widetilde\alpha_n^{(r)}$,
and $\alpha_A$.

Using independent ancillary registers, their
composition provides a block encoding
$U_{mn}^{(r)}$ of the operator
\begin{equation}
    \mathcal O_{mn}^{(r)}
    =
    (P_m^{(r)})^\dagger
    A\widetilde P_n^{(r)},
\end{equation}
with normalization factor
\begin{equation}
    \Lambda_{mn}^{(r)}
    =
    \alpha_m^{(r)}
    \alpha_A
    \widetilde\alpha_n^{(r)}.
\end{equation}

We first prepare the coherent superposition
\begin{equation}
    |\Psi_0\rangle
    =
    \frac{1}{\sqrt{2}}
    \left(
    |0\rangle|r\rangle
    +
    |1\rangle|\widetilde r\rangle
    \right)
    |0^a\rangle,
\end{equation}
where $a$ denotes the total number of block-encoding
ancillary qubits.

Applying $U_{mn}^{(r)}$ conditioned on the control
qubit being in state $|1\rangle$ yields
\begin{align}
    |\Psi\rangle
    =
    \frac{1}{\sqrt{2}}
    \Big(
    &|0\rangle|r\rangle|0^a\rangle
    \nonumber\\
    &+
    |1\rangle
    U_{mn}^{(r)}
    |\widetilde r\rangle|0^a\rangle
    \Big).
\end{align}

The expectation values of the Pauli operators
$X$ and $Y$ acting on the control qubit satisfy
\begin{align}
    \langle X\rangle
    &=
    \operatorname{Re}
    \left[
    \frac{[A_K^{(r)}]_{mn}}
    {\Lambda_{mn}^{(r)}}
    \right],
    \\
    \langle Y\rangle
    &=
    \operatorname{Im}
    \left[
    \frac{[A_K^{(r)}]_{mn}}
    {\Lambda_{mn}^{(r)}}
    \right].
\end{align}

Consequently, the desired cross-Krylov matrix
element is reconstructed as
\begin{equation}
    [A_K^{(r)}]_{mn}
    =
    \Lambda_{mn}^{(r)}
    \left(
    \langle X\rangle+i\langle Y\rangle
    \right).
    \label{eq:app_cross_krylov_protocol_1}
\end{equation}

This protocol requires coherent preparation of
the two initial states in the two branches of
the control qubit. Independent postselected
preparations of the two states are not sufficient
to implement this interference measurement.

\subsubsection{Measurement through direct block encoding}

An alternative protocol avoids explicitly preparing
the normalized second initial state
$|\widetilde r\rangle$.

Substituting its definition into
Eq.~\eqref{eq:app_cross_krylov_element} gives
\begin{equation}
    [A_K^{(r)}]_{mn}
    =
    \frac{
    \langle r|
    (P_m^{(r)})^\dagger
    A\widetilde P_n^{(r)}B
    |r\rangle
    }{
    \|B|r\rangle\|
    }.
\end{equation}

The composite operator
\begin{equation}
    \mathcal O_{mn,B}^{(r)}
    =
    (P_m^{(r)})^\dagger
    A\widetilde P_n^{(r)}B
\end{equation}
can be block encoded by sequentially applying the
individual block encodings, using independent
ancillary registers.

The resulting normalization factor is
\begin{equation}
    \Lambda_{mn,B}^{(r)}
    =
    \alpha_m^{(r)}
    \alpha_A
    \widetilde\alpha_n^{(r)}
    \alpha_B.
\end{equation}

Starting from the state
$|+\rangle|r\rangle|0^a\rangle$, a conventional
Hadamard test applied to the composite block
encoding yields
\begin{equation}
    [A_K^{(r)}]_{mn}
    =
    \frac{\Lambda_{mn,B}^{(r)}}
    {\|B|r\rangle\|}
    \left(
    \langle X\rangle+i\langle Y\rangle
    \right).
    \label{eq:app_cross_krylov_protocol_2}
\end{equation}

Importantly, the normalization factor
$\|B|r\rangle\|$ appearing in the denominator
cancels the corresponding prefactor entering
the transition weights $W_{ij}^{(r)}$.

Thus, the cross-Krylov contribution to the
correlation function can be reconstructed directly
from the unnormalized matrix elements
\begin{equation}
    [\mathcal A_R^{(r)}]_{mn}
    =
    \langle r|
    (P_m^{(r)})^\dagger
    A\widetilde P_n^{(r)}B
    |r\rangle.
\end{equation}
without dividing the measured expectation values
by a potentially small preparation amplitude.

\section{Spectral error and optical conductivity sum rule}
\label{app:spectral_error_sum_rule}

The optical conductivity satisfies the optical sum rule,
which relates its integrated spectral weight to the
thermal expectation value of the kinetic energy
operator $K$,
\begin{equation}
    \int_0^\infty
    \sigma_T(\omega)\,d\omega
    =
    -\frac{\pi}{2N}\langle K\rangle_T,
    \label{eq:optical_sum_rule}
\end{equation}
where we use units in which the electric charge,
lattice spacing, and $\hbar$ are set to unity.
The integral includes the zero-frequency contribution
with the appropriate convention.

Let $\sigma_{M,R,T}(\omega)$ and
$\sigma_{\mathrm{ED},T}(\omega)$ denote the
approximate and exact optical conductivities,
respectively. By the triangle inequality,
\begin{align}
    &\left|
    \int_0^\infty
    \left[
    \sigma_{M,R,T}(\omega)
    -
    \sigma_{\mathrm{ED},T}(\omega)
    \right]d\omega
    \right|
    \nonumber\\
    &\qquad\leq
    \int_0^\infty
    \left|
    \sigma_{M,R,T}(\omega)
    -
    \sigma_{\mathrm{ED},T}(\omega)
    \right|d\omega.
\end{align}

Assuming that both spectra satisfy the optical sum
rule with their corresponding kinetic-energy
expectation values, we obtain
\begin{equation}
    \frac{
    |\langle K\rangle_{M,R,T}
    -
    \langle K\rangle_{\mathrm{ED},T}|
    }{
    |\langle K\rangle_{\mathrm{ED},T}|
    }
    \leq
    \epsilon(M,R,T),
    \label{eq:kinetic_energy_error_bound}
\end{equation}
where
\begin{equation}
    \epsilon(M,R,T)
    =
    \frac{
    \displaystyle\int_0^\infty
    |\sigma_{M,R,T}(\omega)
    -
    \sigma_{\mathrm{ED},T}(\omega)|\,d\omega
    }{
    \displaystyle\int_0^\infty
    |\sigma_{\mathrm{ED},T}(\omega)|\,d\omega
    }.
\end{equation}

Thus, the relative integrated spectral error provides
an upper bound on the relative kinetic-energy error,
provided that the full spectral weight is included
and the sum rule is preserved by the reconstruction
and broadening procedures.

The converse does not generally hold: an accurate
estimate of the kinetic energy does not necessarily
imply an accurate reconstruction of the optical
conductivity, since different spectral distributions
may possess identical integrated spectral weights.

In the numerical calculations, the integration is
performed over a finite frequency window
$[\omega_{\min},\omega_{\max}]$. The above relation
then holds approximately when the spectral weight
outside this window is negligible. The relative
integrated spectral error therefore constitutes a
more stringent convergence criterion, sensitive to
both the total spectral weight and its frequency
distribution.

\section{Finite-sampling noise model}
\label{app:finite_sampling_noise}

To investigate the robustness of FTCQKD against
finite quantum measurement statistics, we introduce
statistical perturbations directly into the quantities
that would be estimated on a quantum computer.

For each random reference state, the Chebyshev
moments are defined as
\begin{align}
    \mu_n^{(r)}
    &=
    \langle r|T_n(\overline H)|r\rangle,
    \\
    \widetilde\mu_n^{(r)}
    &=
    \langle\widetilde r|
    T_n(\overline H)
    |\widetilde r\rangle,
\end{align}
where, in the numerical calculations, the Hamiltonian
is shifted and rescaled as
$\overline H=(H-cI)/\alpha_H$, with
$c=(E_{\max}+E_{\min})/2$ and
$\alpha_H=1.01(E_{\max}-E_{\min})/2$,
ensuring that its spectrum lies strictly within
$[-1,1]$.
The physical Ritz energies are subsequently recovered
by reversing this affine transformation.

Finite-sampling errors are modeled by independent
Gaussian perturbations,
\begin{align}
    \widehat\mu_n^{(r)}
    &=
    \mu_n^{(r)}+\xi_n^{(r)},
    \\
    \widehat{\widetilde\mu}_n^{(r)}
    &=
    \widetilde\mu_n^{(r)}
    +\widetilde\xi_n^{(r)},
\end{align}
with
\begin{equation}
    \xi_n^{(r)},\widetilde\xi_n^{(r)}
    \sim\mathcal N(0,\sigma_\mu^2),
    \qquad n\geq 1.
\end{equation}
The zeroth Chebyshev moments are kept exact,
\begin{equation}
    \widehat\mu_0^{(r)}
    =
    \widehat{\widetilde\mu}_0^{(r)}
    =
    1,
\end{equation}
as required by the normalization of the initial
Krylov states.

The noisy overlap and projected Hamiltonian matrices
are subsequently reconstructed from the same
perturbed Chebyshev moments using the polynomial
identities of the Chebyshev-based formulation.

Similarly, denoting the normalized cross-Krylov
current matrix elements by
\begin{equation}
    (\overline J_R^{(r)})_{mn}
    =
    \langle q_m^{(r)}|
    \frac{J}{\alpha_J}
    |\widetilde q_n^{(r)}\rangle,
\end{equation}
we introduce the noisy estimates
\begin{equation}
    (\widehat{\overline J}_R^{(r)})_{mn}
    =
    (\overline J_R^{(r)})_{mn}
    +
    \zeta_{mn}^{(r)},
\end{equation}
where
\begin{equation}
    \zeta_{mn}^{(r)}
    =
    \frac{\sigma_J}{\sqrt{2}}
    \left(
        \xi_{mn}^{(r,1)}
        +i\xi_{mn}^{(r,2)}
    \right),
\end{equation}
and $\xi_{mn}^{(r,1)}$ and $\xi_{mn}^{(r,2)}$
are independent standard Gaussian random variables.
The normalization factor $\alpha_J=\|J\|$
is adopted in the finite-sampling robustness
benchmarks.
With this convention, the complex perturbations
satisfy
\begin{equation}
    \mathbb E[\zeta_{mn}^{(r)}]=0,
    \qquad
    \mathbb E[|\zeta_{mn}^{(r)}|^2]
    =\sigma_J^2.
\end{equation}

This noise model is motivated by the statistical
fluctuations associated with bounded-outcome quantum
measurements. For a Hadamard-test observable with
outcomes $\pm1$ and expectation value $\mu$, the
variance of its estimator obtained from
$n_{\mathrm{shots}}$ independent measurements is
\begin{equation}
    \operatorname{Var}(\widehat\mu)
    =
    \frac{1-\mu^2}{n_{\mathrm{shots}}}
    \leq
    \frac{1}{n_{\mathrm{shots}}}.
\end{equation}

Consequently, a prescribed statistical precision
$\sigma$ for a Hadamard-test expectation value
can be achieved with a sufficient measurement
budget scaling as
\begin{equation}
    n_{\mathrm{shots}}
    =
    \mathcal O(\sigma^{-2}).
\end{equation}

The Gaussian noise model employed here represents
an idealized description of finite-sampling
fluctuations rather than an exact simulation of
the underlying measurement distributions.

To regularize the noisy generalized eigenvalue
problems, we diagonalize the measured overlap matrix,
\begin{equation}
    \widehat S
    =
    V\Lambda V^\dagger,
\end{equation}
and retain only the eigenvectors associated with
eigenvalues satisfying
\begin{equation}
    \lambda_i>\delta\lambda_{\max},
\end{equation}
where $\lambda_{\max}$ denotes the largest eigenvalue
of the measured overlap matrix and $\delta$ is the
prescribed relative regularization threshold.

The retained Krylov dimension is therefore given by
\begin{equation}
    M_{\mathrm{ret}}
    =
    \sum_{i=1}^{M}
    \mathbf{1}_{\{\lambda_i>
    \delta\lambda_{\max}\}},
\end{equation}
where $\mathbf{1}_{\{\cdot\}}$ denotes the indicator
function.

The projected Hamiltonian is orthonormalized within
the retained subspace according to
\begin{equation}
    H_{\mathrm{eff}}
    =
    \Lambda_{\mathrm{ret}}^{-1/2}
    V_{\mathrm{ret}}^\dagger
    \widehat H
    V_{\mathrm{ret}}
    \Lambda_{\mathrm{ret}}^{-1/2},
\end{equation}
where $V_{\mathrm{ret}}$ contains the retained
overlap eigenvectors and $\Lambda_{\mathrm{ret}}$
contains their corresponding eigenvalues.

The same procedure is applied independently to
both Krylov subspaces, and the corresponding
Ritz energies and transition weights are used
to reconstruct the optical conductivity.

Within each convergence analysis, the noise
amplitudes $\sigma_\mu$ and $\sigma_J$, together
with the relative regularization threshold $\delta$,
are kept fixed as the Krylov dimension $M$ is
increased. This corresponds to maintaining a fixed
nominal statistical precision of the normalized
estimated quantities, rather than a fixed total
measurement budget.

This procedure allows us to investigate whether
increasing the Krylov dimension can systematically
improve the reconstructed dynamical response
without requiring increasingly precise estimates
of the individual measured quantities.

\section{Scaling of the retained Krylov dimension}
\label{app:retained_dimension}
Related investigations of the overlap-matrix spectrum
and the interplay between the retained Krylov dimension
and numerical accuracy have been reported in the
context of ground-state energy estimation
\cite{Lee2024,Oumarou2026,Jain2026CURE,Jain2026STAIR}.
Here, we establish sufficient conditions under which
the retained Krylov dimension grows linearly with $M$,
despite thresholding and finite-sampling errors.
Let $S$ denote the exact overlap matrix and
$\widehat S=S+\Delta S$ its noisy counterpart,
with $\|\Delta S\|\leq\xi$.
Assume that
\begin{equation}
    \lambda_{\max}(S)\leq s_*,
    \qquad
    \frac{\operatorname{Tr}(S)}{M}\geq c_0>0,
\end{equation}
where $s_*$, $c_0$, and $\xi$ are independent of $M$.

By Weyl's eigenvalue perturbation inequality,
\begin{equation}
    \widehat s_i\geq s_i-\xi,
    \qquad
    \widehat s_{\max}\leq s_*+\xi.
\end{equation}
Consequently, every exact overlap eigenvalue satisfying
$s_i>\tau_{\mathrm{eff}}$, where
\begin{equation}
    \tau_{\mathrm{eff}}
    =
    \delta(s_*+\xi)+\xi,
\end{equation}
is guaranteed to satisfy the noisy thresholding
criterion $\widehat s_i>\delta\widehat s_{\max}$.

Let $k$ denote the number of exact overlap eigenvalues
exceeding $\tau_{\mathrm{eff}}$. Since
$M_{\mathrm{ret}}\geq k$, we have
\begin{equation}
    c_0M
    \leq\operatorname{Tr}(S)
    \leq ks_*+(M-k)\tau_{\mathrm{eff}},
\end{equation}
which yields
\begin{equation}
    M_{\mathrm{ret}}
    \geq
    M\frac{c_0-\tau_{\mathrm{eff}}}
    {s_*-\tau_{\mathrm{eff}}}.
\end{equation}
Therefore, for a fixed relative threshold $\delta$
satisfying $\tau_{\mathrm{eff}}<c_0$, and since
$M_{\mathrm{ret}}\leq M$, we obtain
\begin{equation}
    M_{\mathrm{ret}}=\Theta(M).
\end{equation}

For Chebyshev-generated Krylov subspaces,
the assumptions on the exact overlap matrix
are satisfied in a continuum spectral regime
with a bounded angular spectral density
$w(\theta)$, normalized according to
$\int_0^\pi w(\theta)d\theta/\pi=1$.
Indeed, introducing $x=\cos\theta$, the spectral
representation
\begin{equation}
    S_{mn}
    =
    \frac{1}{\pi}\int_0^\pi
    w(\theta)\cos(m\theta)\cos(n\theta)
    \,d\theta
\end{equation}
implies $\lambda_{\max}(S)\leq\|w\|_\infty$
by cosine orthogonality, while the
Riemann--Lebesgue lemma yields
\begin{equation}
    \frac{\operatorname{Tr}(S)}{M}
    \longrightarrow\frac{1}{2}.
\end{equation}

\begin{figure}
        \centering
        \includegraphics[width=0.8\linewidth]{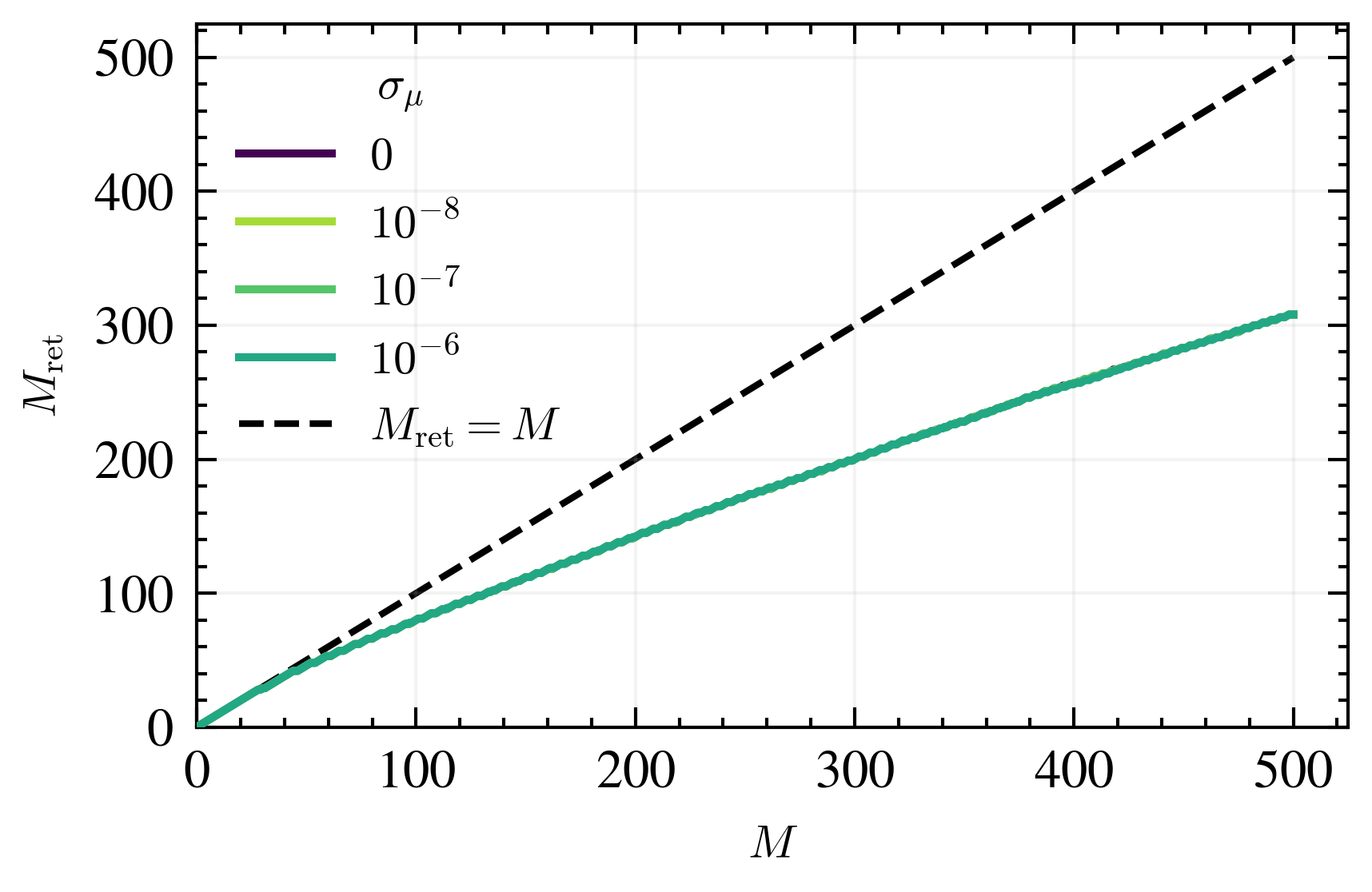}
        \caption{
Retained Krylov dimension $M_{\mathrm{ret}}$
as a function of the Chebyshev Krylov dimension
$M$ for the eight-site one-dimensional Hubbard
model at half filling with periodic boundary
conditions and $U=2t$.
The calculations employ a single diagonal-design
random reference state and a fixed relative
overlap-matrix threshold $\delta=10^{-5}$,
for different statistical noise amplitudes
$\sigma_\mu$.
The dashed black line represents the reference
behavior $M_{\mathrm{ret}}=M$.
}
       \label{fig:retained_dimension}
    \end{figure}

The approximately linear growth of the retained
Krylov dimension is illustrated numerically in
Fig.~\ref{fig:retained_dimension} for different
statistical noise amplitudes.
Although thresholding removes a substantial fraction
of the Krylov directions, the retained dimension
continues to increase with $M$ and exhibits only
a weak sensitivity to the investigated noise amplitudes.

These analytical and numerical results indicate that
overlap-matrix thresholding need not induce premature
saturation of the retained Krylov dimension.
The argument applies independently to both Krylov
subspaces.
At fixed finite Hilbert-space dimension, however,
the exact Krylov rank ultimately saturates, and
fixed statistical precision of individual Chebyshev
moments does not by itself guarantee an
$M$-independent perturbation norm.
\section{Proof of the Krylov convergence theorem}
\label{app:krylov_convergence}

We establish a uniform convergence bound for the
Gaussian-broadened FTLM approximation, explicitly
accounting for the Hamiltonian norm, inverse
temperature, and spectral broadening.

\subsection{Polynomial approximation in Krylov subspaces}

Let $P_M$ denote the orthogonal projector onto the
Krylov subspace of order $M$ generated from a
normalized vector $|v\rangle$, and let
$H_M=P_MHP_M$ denote the projected Hamiltonian.
For any polynomial $p$ of degree smaller than $M$,
the moment-matching property implies
\begin{equation}
p(H)|v\rangle=p(H_M)|v\rangle.
\end{equation}
Consequently, for any continuous function $f$,
\begin{equation}
\begin{aligned}
&\left\|
f(H)|v\rangle-f(H_M)|v\rangle
\right\|
\\
&\qquad\leq
2\min_{p\in\mathcal P_{M-1}}
\max_{x\in[-h,h]}|f(x)-p(x)|,
\end{aligned}
\label{eq:polynomial_krylov_bound}
\end{equation}
where $h=\|H\|$ and $\mathcal P_{M-1}$ denotes
the space of polynomials of degree at most $M-1$.

For the exponential function $f(x)=e^{zx}$,
we consider the truncated Taylor expansion
\begin{equation}
p_{M-1}(x)
=
\sum_{k=0}^{M-1}\frac{(zx)^k}{k!}.
\end{equation}
The corresponding remainder satisfies
\begin{equation}
\max_{x\in[-h,h]}
|e^{zx}-p_{M-1}(x)|
\leq
e^{|z|h}\frac{(|z|h)^M}{M!}.
\end{equation}
Using $M!\geq(M/e)^M$, we obtain
\begin{equation}
\max_{x\in[-h,h]}
|e^{zx}-p_{M-1}(x)|
\leq
e^{|z|h}
\left(\frac{e|z|h}{M}\right)^M.
\label{eq:taylor_exponential_bound}
\end{equation}

We introduce the time cutoff
\begin{equation}
t_*=\frac{M}{8h},
\end{equation}
and assume $M\geq\max\{1,8\beta h\}$.
For $|t|\leq t_*$, we have
\begin{equation}
|-\beta+it|h
\leq\beta h+|t|h
\leq\frac{M}{4}.
\end{equation}
Equation~\eqref{eq:taylor_exponential_bound}
therefore gives
\begin{equation}
\max_{x\in[-h,h]}
|e^{(-\beta+it)x}-p_{M-1}(x)|
\leq e^{-cM},
\end{equation}
where
\begin{equation}
c=\ln(4)-\frac54\simeq0.136294>0.
\end{equation}
The same bound holds for $z=-it$ and $z=-\beta$.

Combining this result with
Eq.~\eqref{eq:polynomial_krylov_bound},
the corresponding Krylov vector approximation
errors are bounded by $2e^{-cM}$ for normalized
initial vectors.

\subsection{Error in the normalized correlation function}

We write the exact stochastic correlation function as
\begin{equation}
C_R(t)=\frac{n_R(t)}{z_R},
\end{equation}
where
\begin{align}
n_R(t)
&=
\frac1R\sum_{r=1}^{R}
\langle r|
e^{(-\beta+it)H}
A e^{-itH}B
|r\rangle,
\\
z_R
&=
\frac1R\sum_{r=1}^{R}
\langle r|e^{-\beta H}|r\rangle.
\end{align}

Similarly, the FTLM approximation is written as
\begin{equation}
C_{M,R}(t)=\frac{n_{M,R}(t)}{z_{M,R}},
\end{equation}
where $n_{M,R}(t)$ and $z_{M,R}$ are obtained
using the corresponding projected Hamiltonians.

Let $H_M^{(r)}$ and $\widetilde H_M^{(r)}$
denote the Hamiltonians projected onto the Krylov
subspaces generated from $|r\rangle$ and
$B|r\rangle$, respectively.

For $|t|\leq t_*$, the preceding polynomial
approximation bounds imply
\begin{align}
&\left\|
\langle r|e^{(-\beta+it)H}
-
\langle r|e^{(-\beta+it)H_M^{(r)}}
\right\|
\leq 2e^{-cM},
\\
&\left\|
e^{-itH}B|r\rangle
-
e^{-it\widetilde H_M^{(r)}}B|r\rangle
\right\|
\leq 2\|B\|e^{-cM}.
\end{align}

Using the triangle inequality and
$\|e^{(-\beta+it)H_M^{(r)}}\|\leq e^{\beta h}$,
we obtain
\begin{equation}
\begin{aligned}
|n_R(t)-n_{M,R}(t)|
&\leq
2\|A\|\|B\|
(1+e^{\beta h})e^{-cM}
\\
&\leq
4\|A\|\|B\|e^{\beta h-cM}.
\end{aligned}
\label{eq:numerator_error}
\end{equation}

Likewise, the partition-function error satisfies
\begin{equation}
|z_R-z_{M,R}|\leq 2e^{-cM}.
\label{eq:partition_error}
\end{equation}

Since the spectra of both the exact and projected
Hamiltonians lie in $[-h,h]$, we have
\begin{equation}
z_R,z_{M,R}\geq e^{-\beta h}.
\end{equation}
Furthermore,
\begin{equation}
|n_{M,R}(t)|
\leq \|A\|\|B\|e^{\beta h}.
\end{equation}

The difference between the normalized correlation
functions can therefore be bounded as
\begin{equation}
\begin{aligned}
|C_R(t)-C_{M,R}(t)|
&\leq
\frac{|n_R(t)-n_{M,R}(t)|}{z_R}
\\
&\quad+
\frac{|n_{M,R}(t)|\,|z_R-z_{M,R}|}
{z_Rz_{M,R}}.
\end{aligned}
\end{equation}
Substituting Eqs.~\eqref{eq:numerator_error}
and~\eqref{eq:partition_error} yields
\begin{equation}
\begin{aligned}
|C_R(t)-C_{M,R}(t)|
&\leq
\|A\|\|B\|e^{-cM}
\left(4e^{2\beta h}+2e^{3\beta h}\right)
\\
&\leq
6\|A\|\|B\|e^{3\beta h-cM},
\end{aligned}
\label{eq:short_time_error}
\end{equation}
valid for $|t|\leq t_*$.

For arbitrary times, unitarity of the real-time
propagators implies
\begin{equation}
|C_R(t)|,\ |C_{M,R}(t)|
\leq \|A\|\|B\|e^{2\beta h}.
\end{equation}
Hence,
\begin{equation}
|C_R(t)-C_{M,R}(t)|
\leq 2\|A\|\|B\|e^{2\beta h}.
\label{eq:long_time_error}
\end{equation}

\subsection{Gaussian-broadened spectral error}

The Gaussian kernel admits the Fourier representation
\begin{equation}
G_\gamma(x)
=
\frac1{2\pi}
\int_{-\infty}^{\infty}
dt\,e^{ixt}e^{-\gamma^2t^2/2}.
\end{equation}
Consequently, the systematic spectral error satisfies
\begin{equation}
\begin{aligned}
\mathcal E_K(M)
&=
\sup_{\omega\in\mathbb R}
|C_{\gamma,M,R}(\omega)-C_{\gamma,R}(\omega)|
\\
&\leq
\frac1{2\pi}
\int_{-\infty}^{\infty}
dt\,e^{-\gamma^2t^2/2}
|C_{M,R}(t)-C_R(t)|.
\end{aligned}
\end{equation}

We split the integral into short- and long-time
contributions,
\begin{equation}
\mathcal E_K(M)
\leq \mathcal E_{\mathrm{short}}
+\mathcal E_{\mathrm{long}}.
\end{equation}

Using Eq.~\eqref{eq:short_time_error} and
\begin{equation}
\int_{-\infty}^{\infty}
dt\,e^{-\gamma^2t^2/2}
=\frac{\sqrt{2\pi}}{\gamma},
\end{equation}
we obtain
\begin{equation}
\mathcal E_{\mathrm{short}}
\leq
\frac{6\|A\|\|B\|}{\sqrt{2\pi}\gamma}
e^{3\beta h-cM}.
\end{equation}

For the long-time contribution, we use the
Gaussian tail inequality
\begin{equation}
\int_{|t|>t_*}
dt\,e^{-\gamma^2t^2/2}
\leq
\frac{\sqrt{2\pi}}{\gamma}
e^{-\gamma^2t_*^2/2}.
\end{equation}
Together with Eq.~\eqref{eq:long_time_error},
this gives
\begin{equation}
\mathcal E_{\mathrm{long}}
\leq
\frac{2\|A\|\|B\|}{\sqrt{2\pi}\gamma}
\exp\left(
2\beta h-\frac{\gamma^2M^2}{128h^2}
\right).
\end{equation}

Combining both contributions establishes
\begin{equation}
\mathcal E_K(M)
\leq
K\left[
e^{3\beta h-cM}
+
e^{2\beta h-\frac{\gamma^2M^2}{128h^2}}
\right],
\label{eq:final_krylov_error}
\end{equation}
where
\begin{equation}
K=\frac{6\|A\|\|B\|}{\sqrt{2\pi}\gamma},
\qquad
c=\ln(4)-\frac54.
\end{equation}
The bound is uniform in frequency, the number of
random reference states, and their realization.

\subsection{Sufficient Krylov dimension}

To ensure $\mathcal E_K(M)\leq\epsilon$, it is
sufficient to require each contribution in
Eq.~\eqref{eq:final_krylov_error} to be smaller
than $\epsilon/2$.

Defining
\begin{equation}
\mathcal L_\epsilon
=
\max\left\{
1,\ln\left(\frac{2K}{\epsilon}\right)
\right\},
\end{equation}
we obtain the sufficient conditions
\begin{align}
M
&\geq
\frac{3\beta h+\mathcal L_\epsilon}{c},
\\
M
&\geq
\frac{8\sqrt{2}h}{\gamma}
\sqrt{2\beta h+\mathcal L_\epsilon}.
\end{align}

Therefore, a sufficient Krylov dimension is
\begin{equation}
M=
\left\lceil
\max\left\{
1,\,
8\beta h,\,
\frac{3\beta h+\mathcal L_\epsilon}{c},\,
\frac{8\sqrt{2}h}{\gamma}
\sqrt{2\beta h+\mathcal L_\epsilon}
\right\}
\right\rceil.
\end{equation}

In asymptotic notation, this yields
\begin{equation}
M=\mathcal O\left(
\beta h+\mathcal L_\epsilon
+
\frac{h}{\gamma}
\sqrt{\beta h+\mathcal L_\epsilon}
\right).
\end{equation}

In particular, at infinite temperature,
\begin{equation}
M=\mathcal O\left(
\mathcal L_\epsilon+
\frac{h}{\gamma}\sqrt{\mathcal L_\epsilon}
\right).
\end{equation}
This completes the proof.
\end{document}